\documentclass[letterpaper,twocolumn,10pt]{article}
\usepackage{usenix2019_v3}

\usepackage{cite}
\usepackage{amsmath,amssymb,amsfonts}
\usepackage{algorithmic}
\usepackage{graphicx}
\usepackage{textcomp}
\usepackage{xcolor}
\usepackage{amsmath,amsfonts}
\usepackage{algorithmic}
\usepackage{algorithm}
\usepackage{array}
\usepackage{subfig}
\usepackage{textcomp}
\usepackage{stfloats}
\usepackage{url}
\usepackage{verbatim}
\usepackage{graphicx}
\usepackage{cite}
\usepackage{xcolor}
\usepackage{bytefield}
\usepackage{booktabs}
\usepackage{xcolor} 
\usepackage{pgfplots}
\usepackage{booktabs}
\usepackage{tabularx}
\usepackage{array}

\def\BibTeX{{\rm B\kern-.05em{\sc i\kern-.025em b}\kern-.08em
    T\kern-.1667em\lower.7ex\hbox{E}\kern-.125emX}}

\begin{document}
\raggedbottom

\title{\Large\bfseries MagWhisper3D: A Magnetic Covert Channel for Design File Leakage in 3D Printers}

\author{
    \begin{minipage}{0.48\textwidth}
        \centering
        {\rm Seyed Ali Ghazi Asgar}\\
        Department of Electrical and Computer Engineering \\
        Texas A\&M University
        \\
        College Station, TX, USA
    \end{minipage}
    \hfill
    \begin{minipage}{0.48\textwidth}
        \centering
        {\rm Narasimha Reddy}\\
        Department of Electrical and Computer Engineering\\
        Texas A\&M University
        \\
        College Station, TX, USA
    \end{minipage}
}
\date{}
\date{}
\date{}
\date{}
\maketitle
\begin{abstract}
Protecting design intellectual property (IP) is a critical
security concern in additive manufacturing systems.
Prior side-channel attacks on 3D printers have exploited
acoustic, optical, vibration, power, and stepper motor
magnetic emissions. However, existing approaches often
require active printing, multiple sensing devices, physical
contact, or a direct line of sight, limiting their practical
applicability. In this work, we introduce a novel magnetic
covert channel that exploits the heating bed of a 3D printer
to covertly exfiltrate design information using a single,
low-cost magnetic sensor.
We characterize these emissions through
analytical modeling using the Biot-Savart law, electromagnetic simulation,
and real-world measurements.
Experimental results
demonstrate the successful reconstruction of a multi-layer  specimen
with high geometric fidelity. Furthermore, we evaluate communication reliability over varying
distances, demonstrate smartphone-based reception, and validate
the applicability of the proposed channel across different
commercially available 3D printer platforms.
\end{abstract}

\section{Introduction}
Additive Manufacturing (AM), also known as 3D printing, has revolutionized modern manufacturing by enabling the creation of complex geometric structures through stacking material layer by layer. Although it was originally developed for prototyping, 3D printing is now employed in diverse industries ranging from aerospace to healthcare, with the global market estimated to reach \$2 trillion by 2030 \cite{prashar2023additive, moneysonigara2025point, marketsandmarketsGlobalPrinting}. Moreover, this technology eliminates extensive processes required by traditional machining methods and allows engineers to design and manufacture complex structures with reasonable geometric quality and precision \cite{gibson2021additive, tofail2018additive, debroy2018additive}.

As the 3D printing industry grows rapidly, new cyber threats and cybersecurity risks also emerge. The transmission of design files across supply chains opens multiple attack vectors, with intellectual property (IP) theft representing a critical concern. Attackers can steal design files and sell them to rival companies or governments, or use them to produce counterfeit components \cite{kurfess2014rethinking, warren2015modern}. While counterfeit items may appear similar to genuine products, they often lack the necessary strength and durability, potentially causing equipment damage and personal injuries. The economic impact is substantial, with IP theft costing companies more than \$200 billion annually \cite{warren2015modern}. Furthermore, reports suggest that 60\% of attackers are former employees \cite{warren2015modern}, highlighting the critical insider threat dimension of AM security and the need for robust defense mechanisms.

To protect  IP during the transmission phase, previous work has proposed streaming-based solutions. Authors in \cite{baumann2017model, tiwari2020cybersecurity} proposed streaming G-code commands line by line instead of sharing the entire design file to protect the client's IP. However, this method introduces significant risks for manufacturers, as malicious clients could send compromised G-code files that damage expensive machinery and compromise manufacturing secrets. To address these mutual security concerns, a novel approach has been proposed wherein design files are segmented into horizontal layers and streamed sequentially, with a real-time STL to G-code translator converting these layers at the manufacturer's site \cite{asgar2025never}. This approach preserves both client design IP and manufacturer process IP.

Another way to steal IP and design files from 3D printers is through side-channel attacks. 3D printers emit various side-channel signals during operation, including optical, magnetic, acoustic, power, and vibration emissions. These indirect physical signals can be exploited to reconstruct printed objects and decode intellectual property. Optical side-channel attacks can reconstruct G-code from visual monitoring data captured by compromised cameras \cite{liang2022hiding, chattopadhyay2025oneoptical}. Power-based side channels exploit stepper motor current measurements to infer motion patterns and reconstruct printing instructions \cite{power_attack}. Vibration-based approaches utilize accelerometer data attached to the printer chassis to identify correlations between vibration spectrograms and nozzle movements \cite{vibration}. Magnetic side-channel attacks exploit electromagnetic emissions from stepper motor coils \cite{magneticjamarani2025practitioner, magneticsong2016my,jamarani2026non}. Additionally, acoustic side-channel attacks have demonstrated that stepper motors and cooling fans generate distinctive noise signatures that can be analyzed and processed by machine learning models to reconstruct G-code and design files \cite{acoustic-chhetri2017confidentiality, acoustical2016acoustic, acoustickubiak2020usefulness,asgar2026quietprint}.

Previous work proposed by Chhetri et al. \cite{chhetri2019tool} demonstrated that by modifying G-code commands through the slicer application, information from the design file can be embedded and transmitted through multiple side-channel leakages, including acoustic emissions, stepper motor magnetic emissions, vibration, and power consumption. They showed that design file information can be encoded in a combination of these emissions in such a way that attackers can decode the signals. However, this approach requires multiple sensors positioned
at different locations around the printer, increasing the
complexity of receiver deployment and data acquisition.
These requirements may limit its applicability in scenarios
where physical access to the printer is restricted.

Firmware-level attacks represent yet another critical threat vector. The widely used Marlin open-source firmware for 3D printers has been shown to contain vulnerabilities exploitable through buffer overflows and compromised communication channels \cite{moore2016vulnerability, moore2017implications}. Malicious firmware modifications can manipulate print metadata, cause thermal runaway conditions, damage printer components, degrade print quality through speed manipulation, and induce under-extrusion or over-extrusion defects \cite{bioprint,asgar2026firewall3d,basu2026scream}. The FLAW3D attack demonstrates how modifying the UART interrupt service routine can alter benign G-code commands into malicious ones, potentially reducing component strength by up to 50\% \cite{flaw3d}.

In this work, we combine firmware modification attacks with heating bed magnetic emissions, a covert channel vector that has not been previously exploited. We demonstrate how critical intellectual property information stored in the 3D printer's memory can be encoded and covertly transmitted through magnetic emissions from the heating bed. Using commodity sensors such as smartphones or dedicated magnetic field sensors, we show how an attacker can decode and steal design file information, thereby exposing a previously unknown vulnerability in additive manufacturing systems. A key distinguishing feature of our approach is that it
requires only a single magnetic sensing device without
physical contact or line of sight. Compared with existing
multimodal approaches, this reduces receiver-side deployment
and data acquisition requirements.

The main contributions of this work are as follows:

\begin{itemize}
    \item Demonstrating the vulnerability and characterizing magnetic emissions from the 3D printer heating bed as a novel covert channel for IP exfiltration
    \item Providing simulation of heating bed magnetic emissions under various operating conditions
    \item Providing real-world test examples demonstrating practical attack scenarios
    \item Modifying the 3D printer firmware to encode intellectual property information and transmit it through heating bed magnetic emissions
    \item Establishing timing constraints and distance limitations for practical attack scenarios using a single commodity magnetic sensing device
\end{itemize}

The rest of this work is organized as follows: Section~\ref{sec:background} provides background on the 3D printing workflow and terminology, and Section~\ref{sec:threat} describes our threat model. Section~\ref{sec:Heated} analyzes the heating bed's structure and characterizes its magnetic emissions through analytical modeling and simulation. Section~\ref{sec:magneticreceiver} details our magnetic receiver and data acquisition setup. Section~\ref{sec:attackMethod} presents our attack method, including firmware modification, modulation scheme, and encoding design, followed by a real-world experiment demonstrating the attack in Section~\ref{sec:realworld}. Section~\ref{sec:additionalEvaluation} presents additional experimental evaluations, including smartphone-based reception, communication reliability over distance, and cross-platform validation. Section~\ref{sec:limitations} discusses limitations and future work. Finally, we conclude our work in Section~\ref{sec:Conclusion}.

\section{3D Printing Workflow and Terminology}
\label{sec:background}

\begin{figure}[!t]
\centering
\includegraphics[width=1\linewidth]{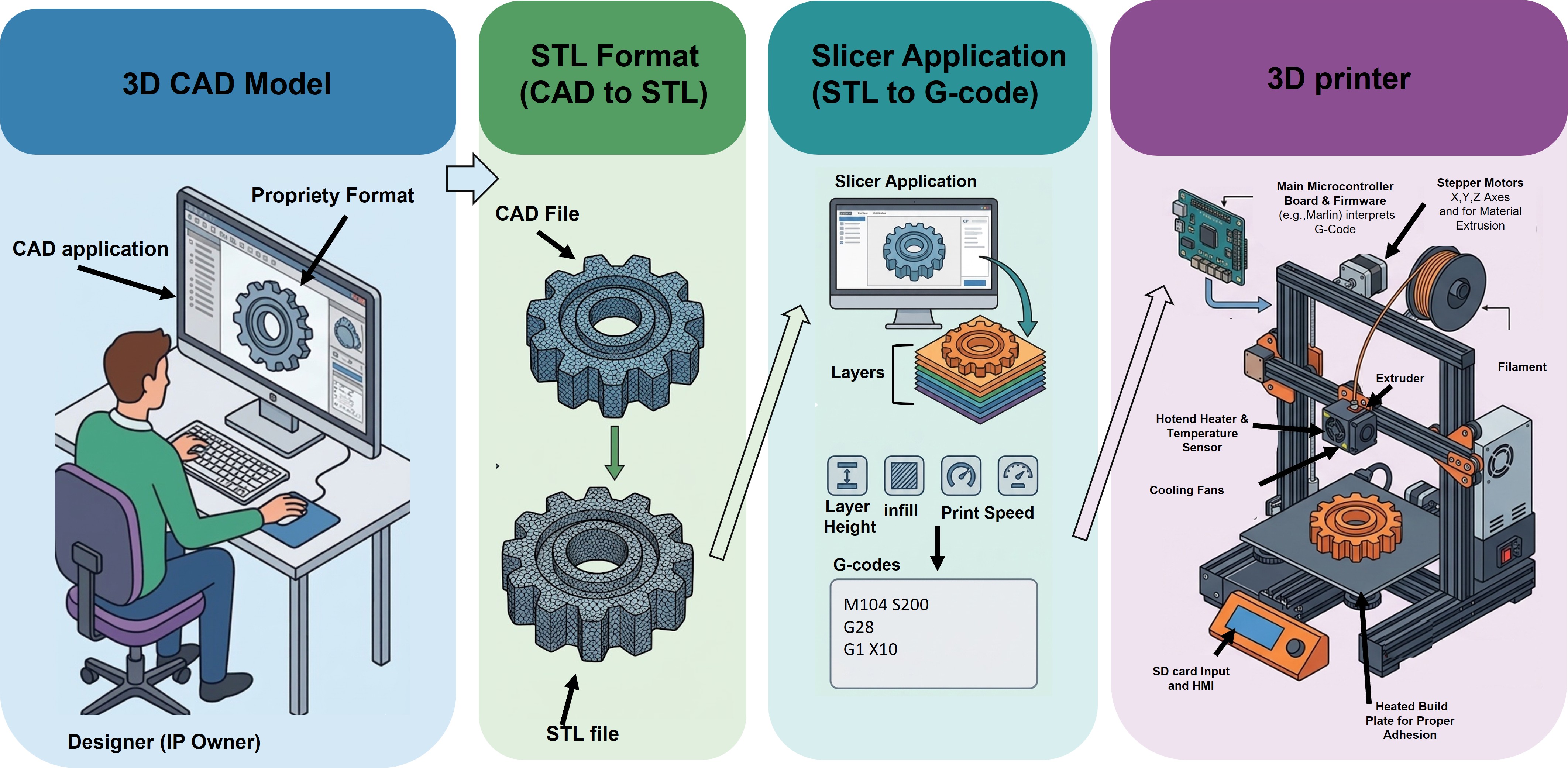}
\caption{Overview of the 3D printing workflow, from CAD
modeling and STL conversion to G-code generation and
firmware-controlled fabrication.}
\label{fig:3dPrintingWorkflow}
\end{figure}

This section introduces the 3D printing workflow, terminology,
and key hardware components
(see Figure~\ref{fig:3dPrintingWorkflow}).

\vspace{3pt}
\noindent\textbf{3D CAD Modeling.}
Designers use Computer-Aided Design (CAD) software, such as
SolidWorks and Fusion 360, to create digital 3D models.
These models are converted into a common format suitable
for additive manufacturing.

\vspace{3pt}
\noindent\textbf{Standard Triangle Language (STL) File.}
STL is a widely used file format in additive manufacturing
that represents the surface geometry of a 3D model using
a mesh of triangles defined by geometric coordinates.

\vspace{3pt}
\noindent\textbf{Slicer Application and G-Code Format.}
A slicer converts STL files into G-code instructions based
on printing parameters and machine specifications. G-code
controls nozzle movements, temperatures, cooling fans,
and material extrusion. For example, \texttt{G28} homes
the axes, \texttt{M104 S200} sets the nozzle temperature
to 200$^\circ$C, and \texttt{M106 S255} activates the cooling
fan at maximum speed. The command \texttt{G0 X10 Y20}
moves the nozzle to a specified position, while
\texttt{G1 X20 Y20 E5} specifies a linear movement
with extrusion, depending on the current extrusion state.

\vspace{3pt}
\noindent\textbf{3D Printer Firmware.}
The firmware controls printer operation through its
microcontroller. Marlin is a widely adopted open-source
3D printer firmware~\cite{flaw3d,MarlinFirmware}.
It interprets G-code commands received from a host
computer or SD card and generates hardware control
signals. It also implements safety mechanisms, including
thermal runaway protection, axis limit checking, and
emergency stops.

\vspace{3pt}
\noindent\textbf{3D Printer Hardware Components.}
A typical fused deposition modeling (FDM) printer
consists of the following components:

\begin{itemize}
    \setlength{\itemsep}{2pt}
    \setlength{\parsep}{0pt}

    \item \textbf{Stepper Motors}: Control motion along
    the X, Y, and Z axes and drive filament extrusion.

    \item \textbf{Heated Build Plate}: Maintains the
    temperature required for filament adhesion using
    temperature sensor feedback.

    \item \textbf{Hotend Heater and Temperature Sensor}:
    Melt the filament and regulate nozzle temperature
    through closed-loop control.

    \item \textbf{Cooling Fans}: Cool deposited material
    and maintain appropriate hotend operating temperatures.

    \item \textbf{Endstop Switches}: Establish reference
    positions during the homing procedure.

    \item \textbf{Main Microcontroller Board}: Executes
    firmware, interprets G-code, and coordinates printer
    hardware components.

    \item \textbf{Firmware Update Mechanism}: Enables
    firmware installation through USB, SD cards, or
    over-the-air updates, depending on the printer.
    Insufficient firmware integrity verification may
    expose the printer to malicious firmware modifications.
\end{itemize}

\section{Threat Model}
\label{sec:threat}

\subsection{Assets to Protect}

The primary asset of a 3D printer owner is the IP embodied in the design file. It is critical to keep the design file confidential, preventing unauthorized access, theft, sabotage, or modification. Design files represent significant investments in research, development, and innovation, and their compromise can lead to counterfeit production, competitive disadvantage, and financial loss. Additionally, the G-code instructions and manufacturing process parameters constitute valuable trade secrets that manufacturers wish to protect from competitors. These include proprietary slicing configurations, printing speeds, temperature profiles, and other machine-specific optimizations that differentiate a manufacturer's capabilities and product quality. Both the design IP and the manufacturing process secrets must remain confidential and intact throughout the printer's operation and any data transmission across supply chains.

\subsection{Attack Assumption}

In this work, we assume that the attack takes place in two phases. The first phase involves \textbf{replacing the 3D printer firmware} with a malicious version. We assume the attacker can write a modified firmware image to the printer through at least one update channel. Firmware can be updated through an SD card containing a new firmware binary file, and the printer installs it automatically when the card is inserted \cite{rossel2025security}. This mechanism can be abused in several ways. A \textbf{malicious insider} may deliberately place an infected firmware binary on the SD card. Alternatively, a \textbf{self-propagating program} on infected SD cards could install the same image without user action. Firmware compromise can also occur at the \textbf{open-source community} level \cite{flaw3d}. Since Marlin is open-source firmware, a malicious code addition or modification introduced by contributors could affect all machines that install the compromised version. A \textbf{supply-chain attacker} could instead add a hardware implant to the main board that bypasses firmware. Firmware compromise can therefore result from malicious insiders, compromised open-source updates, or malware that abuses the update mechanism.

In the second phase of the attack, the attacker requires a receiver device equipped with a magnetic sensor placed in the vicinity of the 3D printer. We consider two instantiations. The first is a compromised mobile device, such as a smartphone or tablet already present near the printer, on which malicious software passively logs the built-in magnetometer and later uploads the recorded data once the device regains network connectivity outside the facility. Using a phone requires that the phone itself be compromised, which we treat as a separate precondition. The second is a dedicated, low-cost magnetic sensor and logger planted near the printer by an insider or during a brief visit. We tested both a dedicated magnetic sensor and a commodity smartphone as receivers. In either case, the receiver does not need to be attached to or connected with the printer; it only needs to be close to the printer.

Transmission is triggered by the printer itself. The malicious firmware monitors the print job status and begins transmitting only once the current job has completed and the print head and bed are stationary. The trigger requires no network link. A further refinement would be to add a time-of-day check, which requires a real-time clock, so that an attacker retrieving logged data knows when to expect the signal and the receiver can be duty-cycled to conserve power.

Reception requires two brief proximity events: placing the receiver near the printer and later retrieving the recorded data. For the first event, a worker could leave a smartphone on the workbench next to the printer, or an insider could conceal a custom, low-cost sensor and logger underneath the table or behind adjacent equipment.

The proposed channel offers distinct advantages over
direct file copying and conventional network-based
exfiltration. Not all 3D printers have network connectivity,
and network access may be restricted in security-sensitive
manufacturing environments. Furthermore, unauthorized
file copying by an employee may raise suspicion, whereas
the presence of a smartphone near a printer may be
consistent with ordinary workplace activities. These
considerations highlight the practical security relevance
of physical information leakage, even in environments
where conventional digital communication channels are
restricted. 

\subsection{Attack Scenario}

The primary attack scenario in this work is a firmware-implanted covert channel that uses magnetic emissions from the heating bed as its carrier. Malicious firmware installed on the printer modulates the heating bed's power consumption in a controlled manner to encode intellectual property extracted from the printer's memory. This modulation of electrical current through the heating bed's element generates encoded magnetic field emissions. An attacker near the printer uses a magnetic sensor to capture these emissions. The sensor records the field variations that correspond to the encoded design-file information. Finally, the captured data is processed using signal analysis and decoding algorithms to reconstruct the original intellectual property (design files or G-code instructions), allowing the attacker to exfiltrate sensitive information.

Rather than transmitting during active printing, the malicious firmware initiates transmission only once the print job has completed and the printer is idle, for three reasons. First, during printing, the print head and build plate are in motion, which affects the quality of the magnetic signal received by the sensor. Second, the stepper motors also produce magnetic emissions that vary over time and add noise to the channel. Third, modulating the heating bed's temperature during active printing risks affecting print quality, which could alert the owner. By confining transmission to the idle period after printing, the attacker avoids these sources of interference while still exfiltrating the encoded design information.

\section{Heated Build Plate Structure and Magnetic Emission}
\label{sec:Heated}

In this section, we will examine the structure and characteristics of the heated build plate, including its electrical and magnetic properties. We will analyze how the heating bed generates electromagnetic emissions during operation and provide simulation results demonstrating the distribution of magnetic fields in the surrounding area of the 3D printer. Understanding the magnetic characteristics of the heating bed is essential for both evaluating the vulnerability to covert channel attacks and understanding the associated security implications.

\subsection{Heating Bed Design and Electrical Characteristics}

\begin{figure}[!t]
\centering
\includegraphics[width=0.5\linewidth]{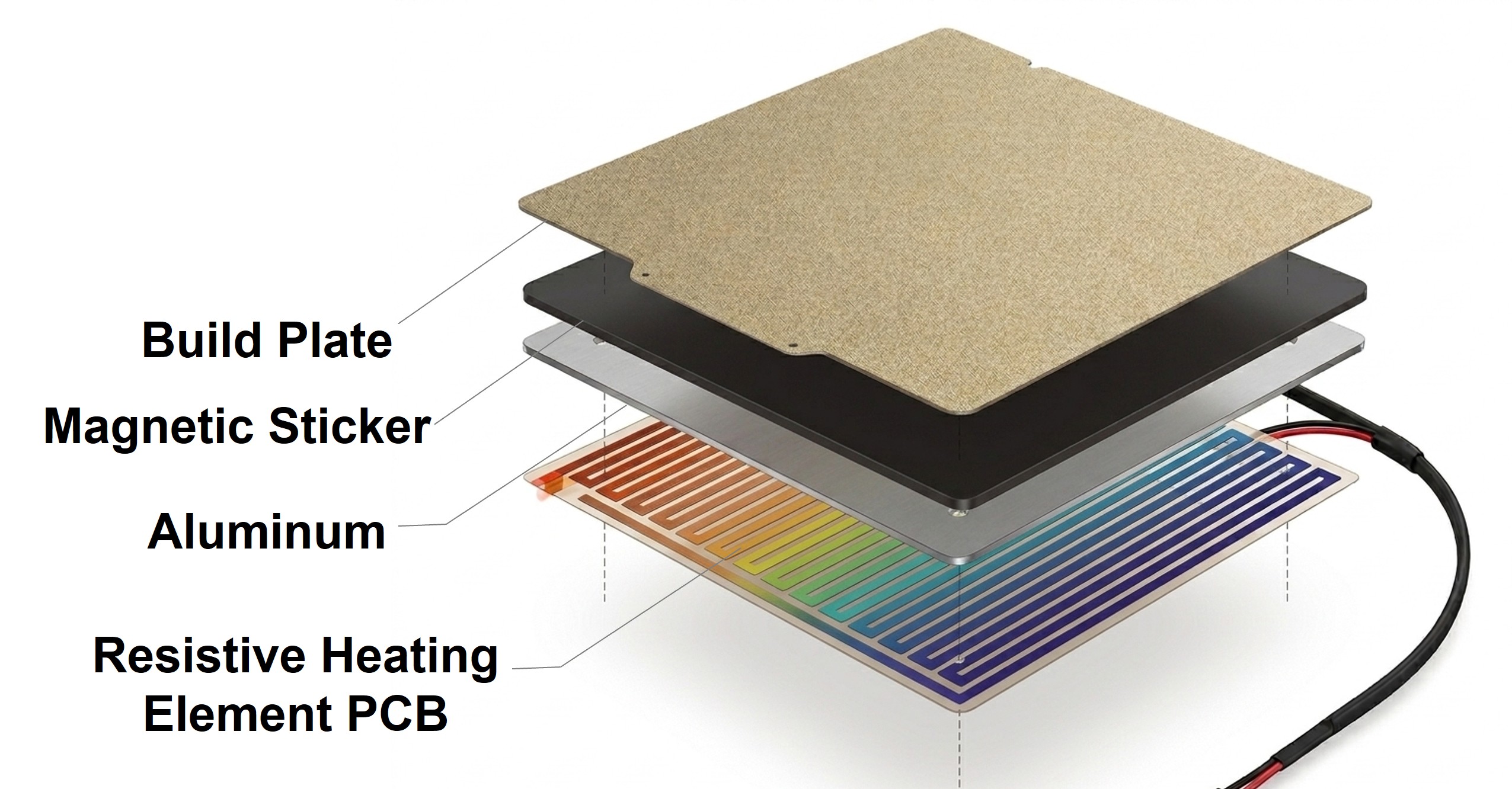}
    \caption{Cross-sectional view of the 3D printer heating bed assembly. The structure consists of multiple layers: the build plate (top surface) where objects are printed, a magnetic sticker layer for bed adhesion, an aluminum heat spreader plate that distributes heat evenly, and the resistive heating element PCB at the base.}
\label{fig:buildplate2}
\end{figure}

As shown in Figure~\ref{fig:buildplate2}, the heating bed assembly consists of multiple layers: a resistive heating PCB at the base containing the serpentine trace pattern, a thermally conductive aluminum substrate above it for heat distribution, and a flexible magnetic sticker layer on top. Newer models like the Elegoo Neptune 3 Pro use this magnetic sticker design, which allows the build plate to easily detach and reattach magnetically, eliminating traditional mechanical clamps and improving user convenience.

When electrical current flows through this resistive element, it generates heat according to Joule's law: $P = I^2 R$, where $P$ is power dissipation, $I$ is the current flowing through the heating element, and $R$ is the resistance. The firmware controls the heating bed temperature through Pulse Width Modulation (PWM), where the duty cycle of the electrical signal determines the average power delivered to the heating element. 

The heating bed can be controlled using either alternating current (AC) or direct current (DC). In this work, we use an Elegoo Neptune 3 Pro 3D printer as our test case. The heating bed in this printer is controlled via a MOSFET that controls a 24-volt supply through PWM. The heating element has a resistance of approximately 2.3 ohms and a maximum rated wattage of 250 W. Using Ohm's law and Joule's law, the maximum current that can flow through the heating element during operation is $\approx$ 10.4 \text{ A}. The size of the build plate varies based on the printer model and intended application. Our build plate is a square of 220 mm × 220 mm.

\subsection{Magnetic Characteristics of the Heating Bed}
During operation, the current flowing through the heating bed's resistive element generates a time-varying magnetic field according to the Biot-Savart law. The Biot-Savart law describes the magnetic field produced by a current-carrying conductor as:
\begin{equation}
d\vec{B} = \frac{\mu_0 I}{4\pi} \frac{d\vec{l} \times \vec{r}}{r^3}
\end{equation}
where $d\vec{B}$ is the infinitesimal magnetic field contribution from a current element $d\vec{l}$, $I$ is the current, $\vec{r}$ is the position vector from the current element to the field point, $r$ is the magnitude of $\vec{r}$, and $\mu_0$ is the permeability of free space ($4\pi \times 10^{-7}$ T·m/A). By integrating this law over the entire current-carrying conductor, the total magnetic field can be calculated for any conductor geometry.

For a finite wire of length $L$ carrying current $I$, integrating the Biot-Savart law yields the magnetic field at a perpendicular distance $r$ from the wire (see Figure \ref{fig:serenpitine}):
\begin{equation}
B = \frac{\mu_0 I}{4\pi r} \left( \frac{L_1}{\sqrt{r^2 + L_1^2}} + \frac{L_2}{\sqrt{r^2 + L_2^2}} \right)
\end{equation}
where $B$ is the magnetic field strength (in Tesla), $I$ is the current flowing through the conductor (in Amperes), $r$ is the perpendicular distance from the wire (in meters), and $L_1$ and $L_2$ are the distances along the wire from the perpendicular point to each end of the finite segment. 

As an example, consider a resistive trace segment of length $L = 19$ cm  carrying a current of $I = 10.4$ A at a perpendicular distance of $r = 5$ cm (0.05 m) from the measurement point. Assuming the perpendicular point is at the midpoint of the wire segment, we have $L_1 = L_2 = 9.5$ cm.

Using the finite wire formula:
\begin{equation}
B = 2.08 \times 10^{-5}
\left(
2 \times \frac{0.095}{\sqrt{0.05^2 + 0.095^2}}
\right)
\approx 
36.8\,\mu\text{T}
\end{equation}

\vspace{-6pt}
\subsection{Magnetic Field Distribution Simulation and Analytical Analysis}

\begin{figure}[!t]
\centering
\includegraphics[width=1\linewidth]{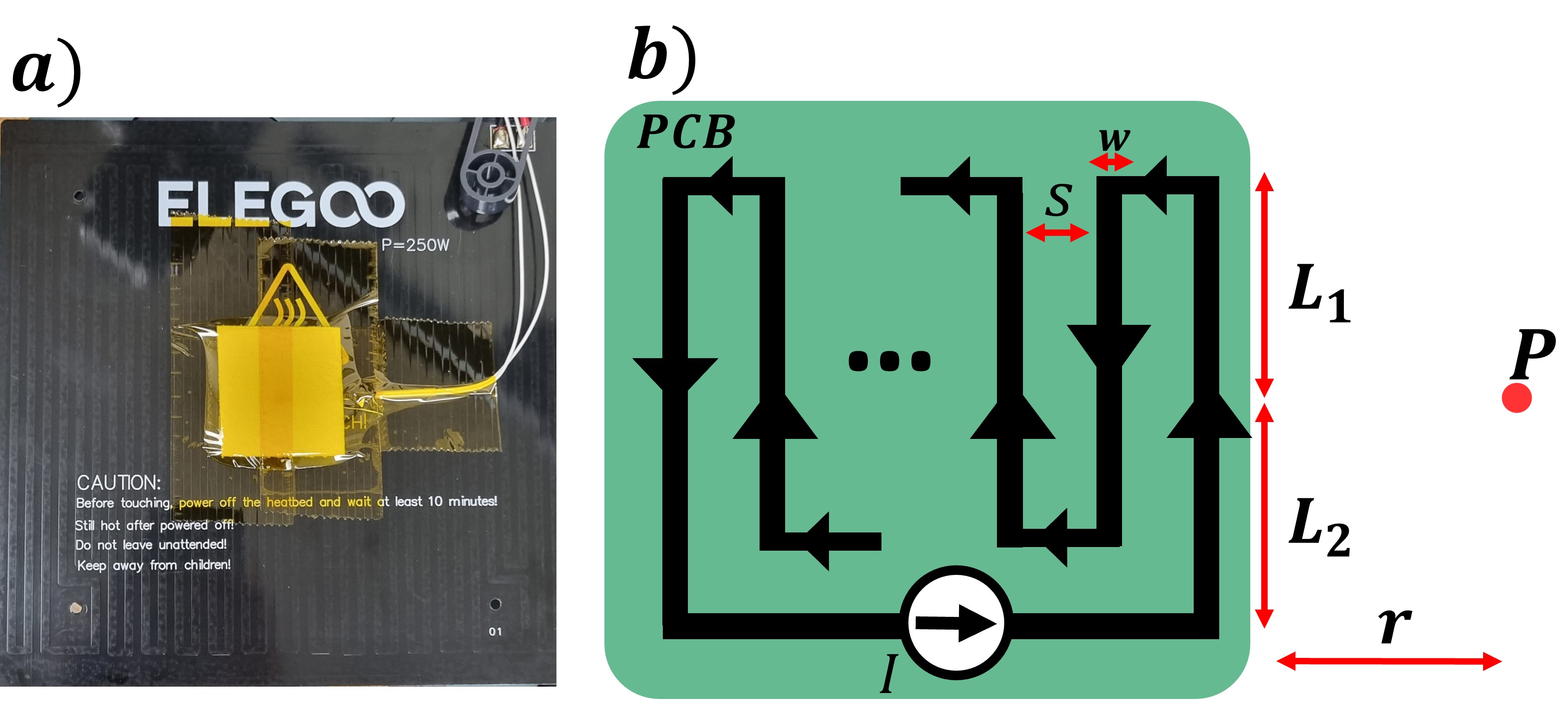}
    \caption{(a) Resistive PCB heater of a 3D printer. (b) Serpentine pattern of the heating bed resistive traces. Multiple parallel wire segments carry current in alternating directions, separated by spacing $s$. The magnetic field is measured at point $P$.}
\label{fig:serenpitine}
\label{fig:elegooBed}

\end{figure}

Although we calculate this magnetic field strength using a straight wire, it is important to note that the heating element of a 3D printer  has a serpentine (meander) pattern (see~Figure~\ref{fig:serenpitine}). In regions where parallel traces carry opposite currents, the magnetic fields may nearly cancel, resulting in weak emissions. 
 
For instance, our printer consists of \(N=34\) parallel vertical traces arranged in a serpentine pattern (see Figure~\ref{fig:elegooBed}), where adjacent traces carry currents in opposite directions. Let the current be \(I=10.4\,\mathrm{A}\), the lengths of each finite straight segment be \(L_1=L_2=9.5\,\mathrm{cm}\), the spacing between adjacent traces be \(d=6.5\,\mathrm{mm} = s + w = 3\,\mathrm{mm} + 3.5\,\mathrm{mm}\), and the observation point \(P\) be located at a distance \(r=5\,\mathrm{cm}\) from the nearest trace. The magnetic field contribution of the \(n\)-th trace is then given by \( B_n = (-1)^{n-1}\dfrac{\mu_0 I}{4\pi r_n}\left(\dfrac{2L_1}{\sqrt{r_n^2+L_1^2}}\right) \), where \(r_n=r+(n-1)d\), and the factor \((-1)^{n-1}\) accounts for the alternating current direction. Summing over all 34 traces gives \( B_{\mathrm{net}}=\sum_{n=1}^{34} B_n \). For the present values, the first few contributions are approximately \(+36.8\,\mu\mathrm{T}\), \(-31.64\,\mu\mathrm{T}\), \(+27.51\,\mu\mathrm{T}\), and \(-24.15\,\mu\mathrm{T}\), showing strong cancellation between neighboring conductors. The total magnetic field obtained by summing all 34 contributions is \(B_{\mathrm{net}} \approx 18.55\,\mu\mathrm{T}\). This example demonstrates that, although a single straight trace produces a field of 36.8$\mu\mathrm{T}$, the serpentine geometry substantially reduces the net magnetic-field emission by almost half as adjacent traces carry opposite currents.

\begin{figure}[!b]
\centering
\includegraphics[width=0.7\linewidth]{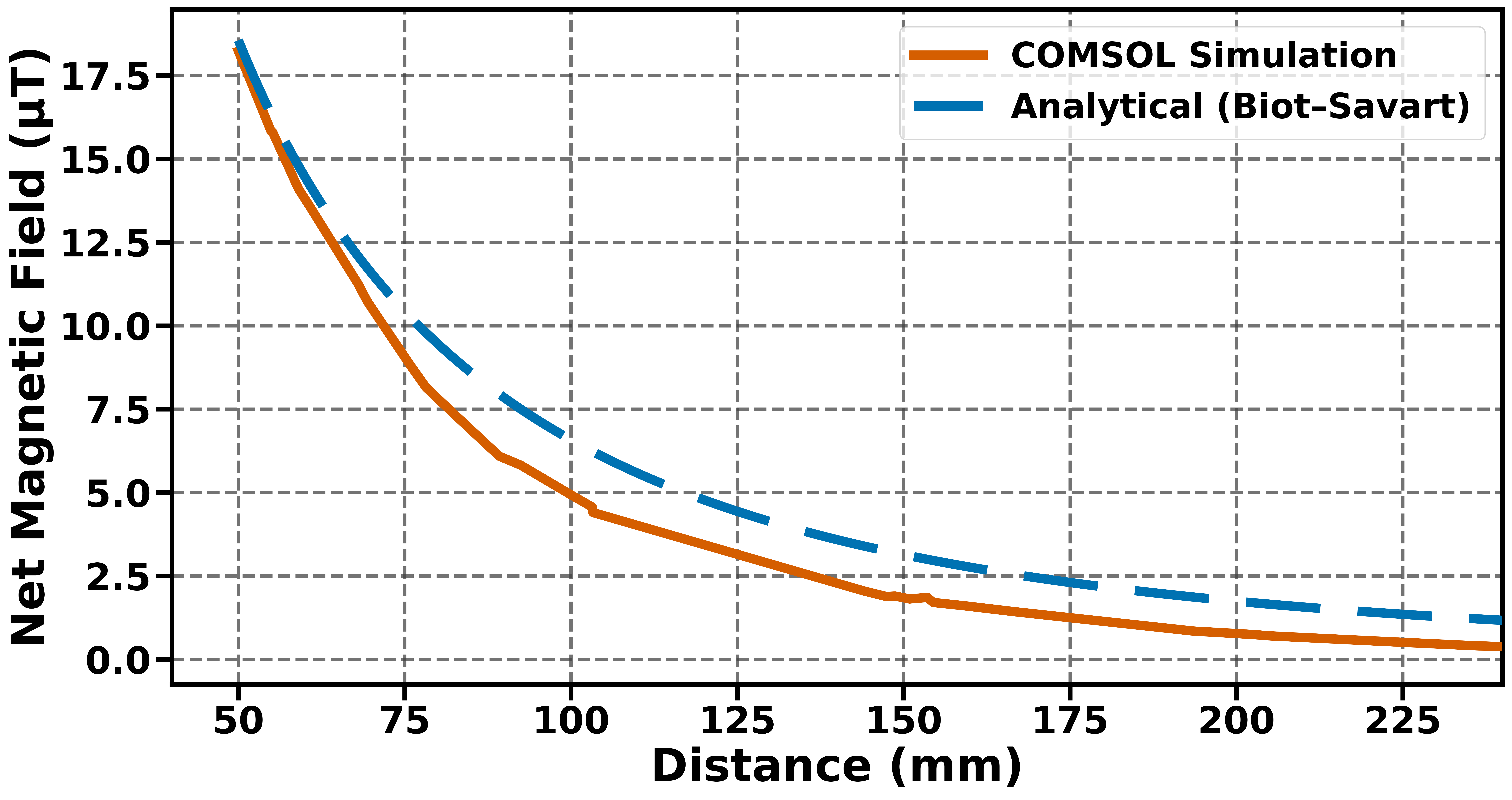}
\caption{Comparison of net magnetic field strength on the sides of the heating bed as a function of distance. The orange line represents results from COMSOL Multiphysics simulation of the actual serpentine heating bed geometry, while the blue line shows analytical calculations using the Biot-Savart law for a serpentine pattern with 34 wires as finite wire segments.}
\label{fig:B_field_comparison}
\end{figure}

To evaluate the analytical model and characterize the magnetic 
field distribution around the heating bed, we performed an 
electromagnetic simulation using COMSOL Multiphysics. As shown 
in Figure~\ref{fig:B_field_comparison}, the analytical and 
simulation results exhibit similar distance-dependent trends, 
with a maximum absolute difference of approximately 
$1.86\,\mu\mathrm{T}$ over the evaluated observation distances. 
This difference indicates that the simplified finite-wire model 
provides an approximation of the simulated magnetic field 
distribution rather than an exact representation of the heating 
bed geometry.

\subsection{Real-World Measurements of 3D Printer Heating Bed Magnetic Leakage}
Real-world measurements are essential to complement our simulations, as the simulation does not account for geometric irregularities, ambient noise, or magnetic interference from the surrounding environment. To this end, we developed custom firmware that operates as the malicious firmware. This firmware provides direct control over the heating bed pin on the 3D printer motherboard. By applying a PWM signal to this pin, we were able to regulate the current supplied to the heating bed and, consequently, the magnetic field in the surrounding environment. It should be noted that the Earth's average magnetic field is approximately 50\,$\mu$T; therefore, a DC offset of this magnitude is expected in the measurements, with its sign depending on the sensor orientation.

\begin{figure}[!b]
\centering
\includegraphics[width=0.7\linewidth]{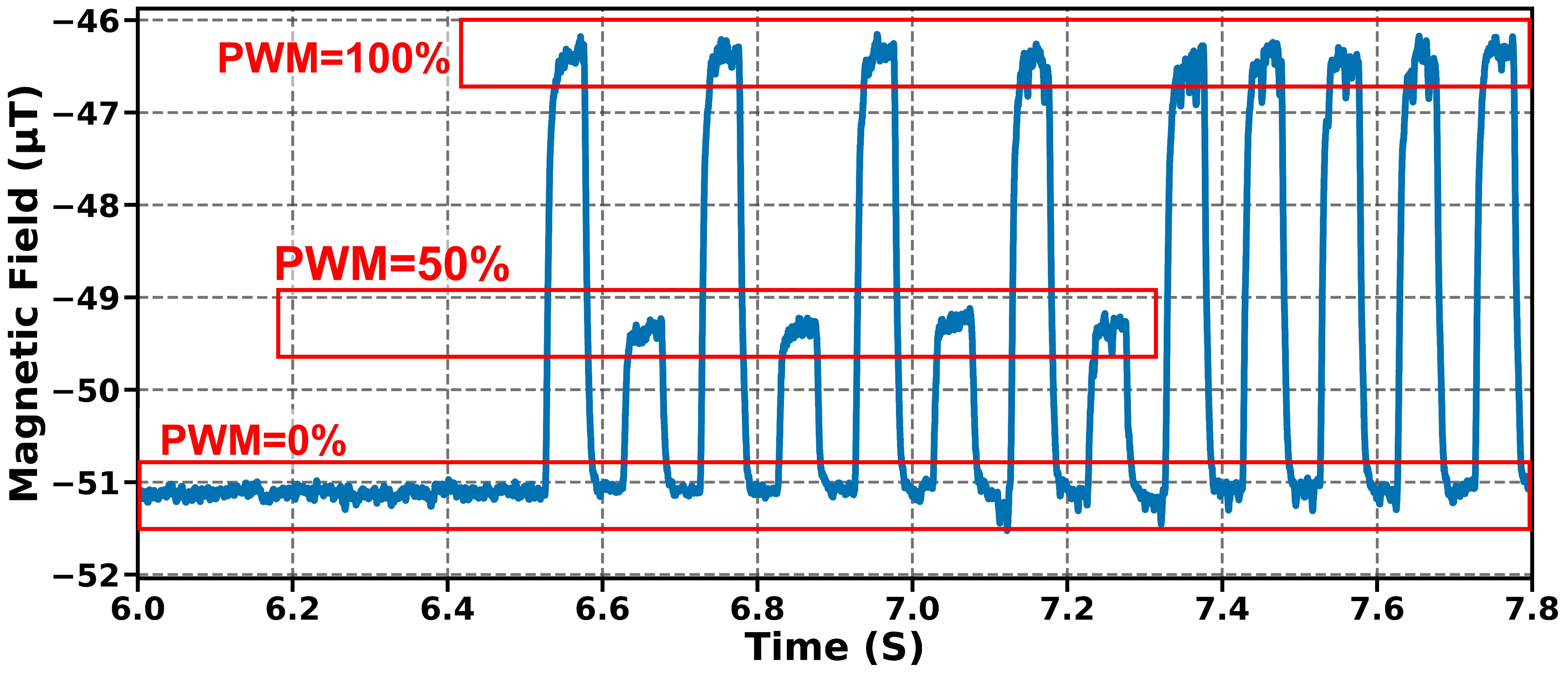}
\caption{Magnetic sensor output at three heating bed
PWM duty cycles: 0\%, 50\%, and 100\%, using a
24\,V supply.}
\label{fig:magneticSensorSingal}
\end{figure}

We performed our test by placing a magnetic sensor at the
top center of the heating bed, 4\,cm above the plate.
As shown in Figure~\ref{fig:magneticSensorSingal},
at a PWM duty cycle of 100\%, the measured magnetic
field is $-46.5\,\mu$T. At a 50\% duty cycle, the
measured field is $-49.5\,\mu$T, while at a 0\% duty
cycle, the field is approximately $-51\,\mu$T.
The resulting maximum magnetic field variation is
approximately 4.5\,$\mu$T.

The analytical and simulation studies characterize the
spatial distribution and distance-dependent attenuation
of the magnetic field along the side of the heating bed.
The experimental measurements, performed above the center
of the heating bed, instead characterize the magnetic
field response to different PWM duty cycles. Together,
these complementary evaluations provide insight into
the spatial characteristics and controllability of
heating-bed magnetic emissions. Since the evaluations
consider different observation geometries, their absolute
magnetic field magnitudes are not directly comparable.

\section{Magnetic Receiver and Data Collection}
\label{sec:magneticreceiver}

\begin{figure}[!b]
\centering
\includegraphics[width=0.5\linewidth]{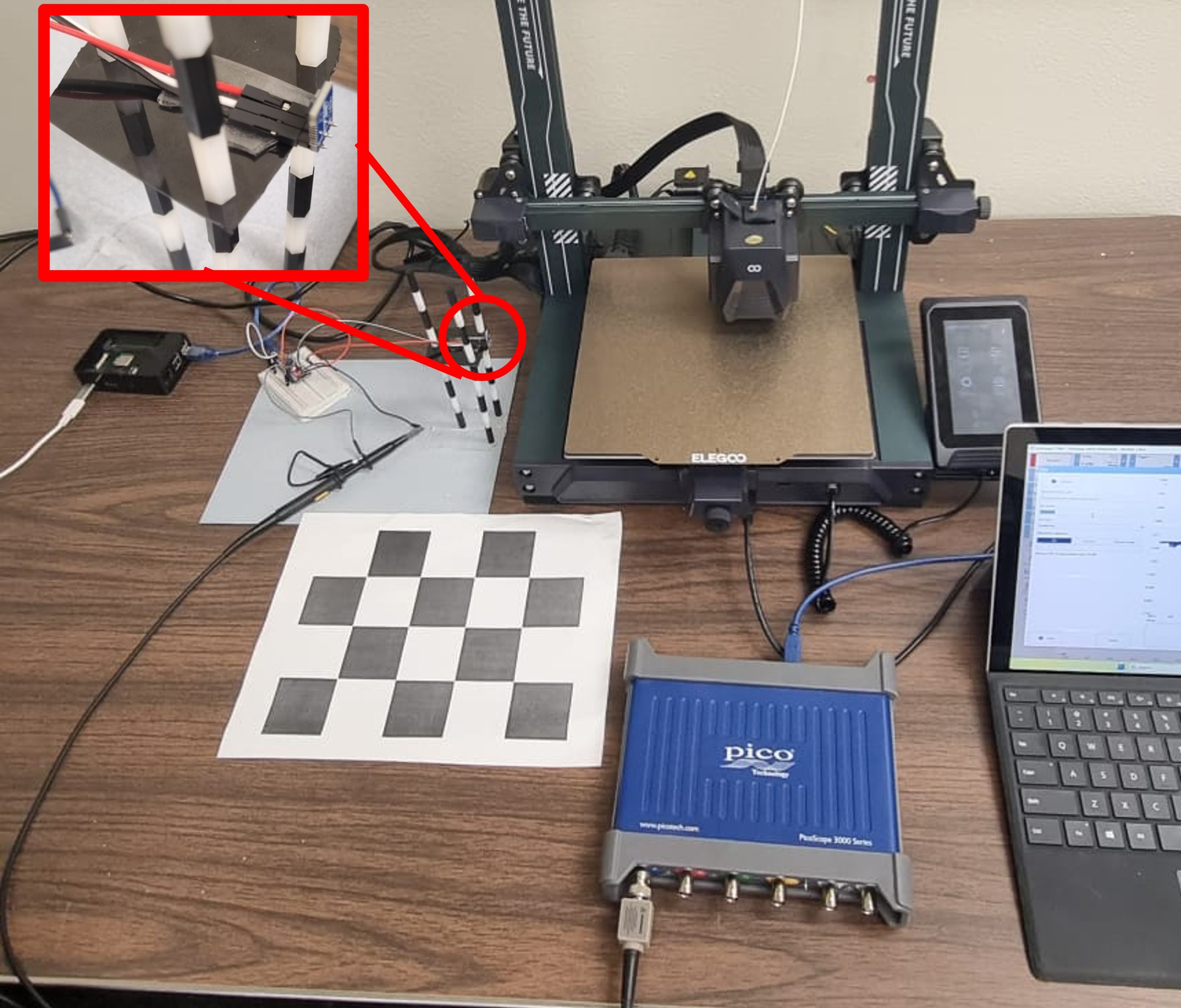}
\caption{Data acquisition setup showing the magnetic sensor positioned  near  the 3D printer, acting as a receiver for the transmitted magnetic field signal.}

\label{fig:dataAcquisitionSetup}
\end{figure}

In this section, we will provide information about our magnetic sensor and data acquisition setup (see Figure~\ref{fig:dataAcquisitionSetup}). We then evaluate the quality of the received magnetic signal under different conditions using the Q-factor.

\subsection{Magnetic Sensor}
The findings of the previous subsection indicate that the magnetic field variation is on the order of a few $\mu$T, which requires a sensor that can capture this order of magnetic field. Therefore, we used the ALT021-10E-EVB02, which is a Tunneling Magnetoresistance (TMR) magnetic sensor capable of measuring fields in the range of $\pm250\,\mu\mathrm{T}$, with a sensitivity of 2.5\,V/V/mT, which is suitable for our use case.

\subsection{Data Acquisition System}
To collect the data from the magnetic sensor, we used the PicoScope 3000 oscilloscope with a 100 kS/s configuration.

\subsection{Signal Quality over Distance}

As the magnetic field attenuates with increasing distance, it is important to determine the range at which our magnetic receiver can reliably detect the heating bed's magnetic field. Hence, different tests were conducted by placing the sensor at various locations around the 3D printer: the left side, front side, and top side, at incremental distances from the printer. The heating bed was driven with a 10\,Hz on/off signal (24\,V and 0\,V), and the output was sampled using the magnetic sensor.

To quantify the signal quality and assess how well the heating bed 
signal can be distinguished from noise, we first separated the on and 
off sections of the received signal. Next, the Q-factor was computed 
as the ratio of the separation between the mean signal levels to the 
sum of their standard deviations \cite{qfactorSNR}:
$$
Q = \frac{\mu_{\mathrm{on}} - \mu_{\mathrm{off}}}
{\sigma_{\mathrm{on}} + \sigma_{\mathrm{off}}}
$$
where $\mu_{\mathrm{on}}$ and $\mu_{\mathrm{off}}$ are the mean 
voltage values of the on and off states, respectively, and 
$\sigma_{\mathrm{on}}$ and $\sigma_{\mathrm{off}}$ are their 
corresponding standard deviations. To express this signal separation 
metric on a logarithmic scale, the Q-factor in decibels is defined as:
$$
Q_{\mathrm{dB}} = 20\log_{10}(Q)
$$
A higher Q-factor indicates greater separation between the on and 
off states relative to their noise variability, making the received 
signal easier to decode reliably.

\begin{figure}[!t]
\centering
\includegraphics[width=0.5\linewidth]{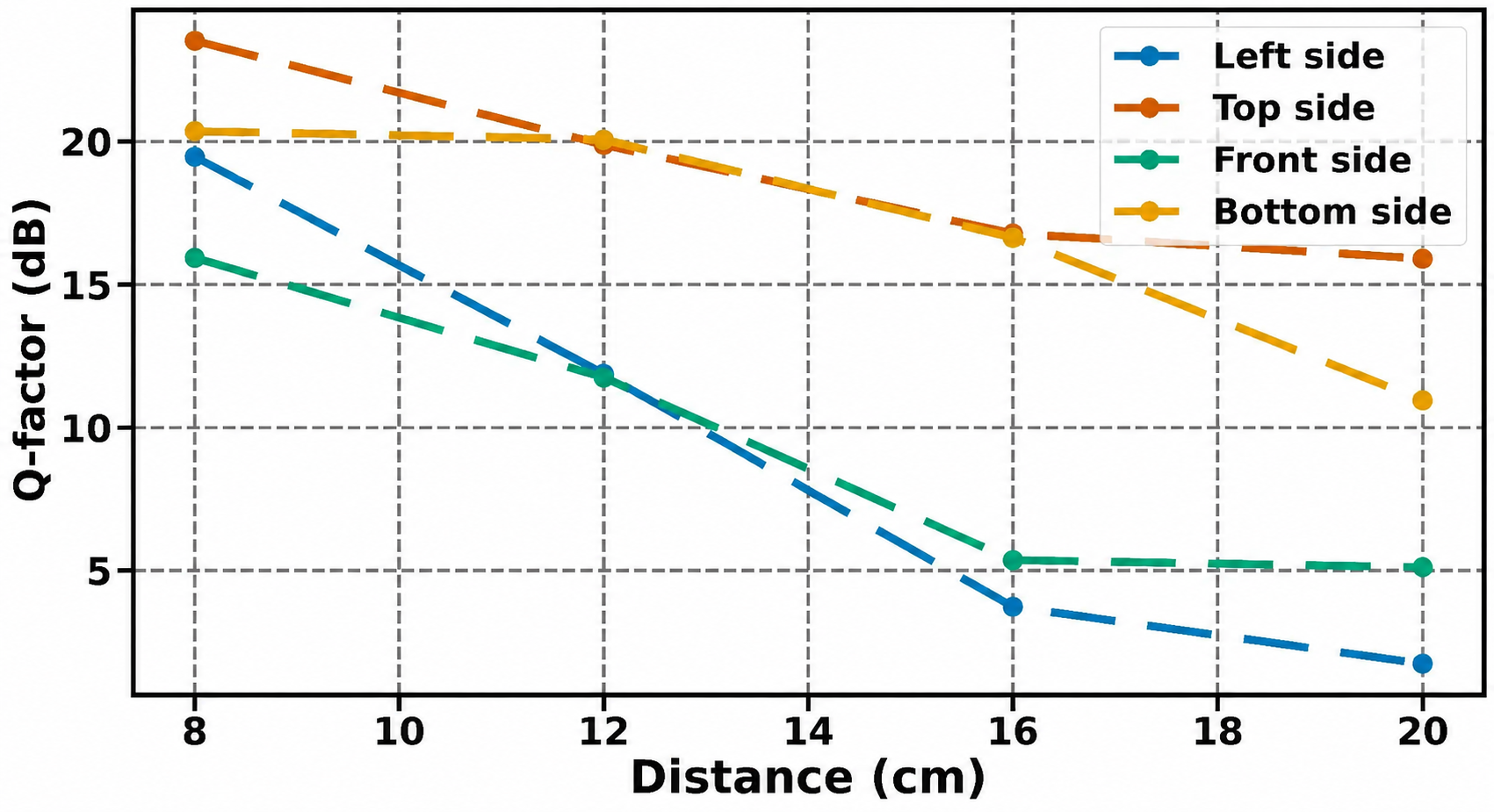}
\caption{Measured Q-factor in decibels 
of the received on/off pulse signal at four locations around the 
3D printer: front, left, top, and bottom.}
\label{fig:snr_by_location}
\end{figure}

The Q-factor of the collected data at various distances is presented 
in Figure~\ref{fig:snr_by_location}. Measurements began at 8\,cm 
from the build plate and were incremented by 4\,cm at each step. 
A notable observation is that the left and front sides of the printer 
exhibit similar Q-factor values, whereas the top side yields the 
highest Q-factor overall. This can be attributed to the geometry 
of the heating bed, which can be approximated as a current-carrying 
loop. A sensor positioned above the center of the loop is aligned 
with the axis of maximum magnetic flux and therefore measures a 
stronger field than sensors placed along the sides of the loop do.

\begin{figure}[!t]
\centering
\includegraphics[width=0.8\linewidth]{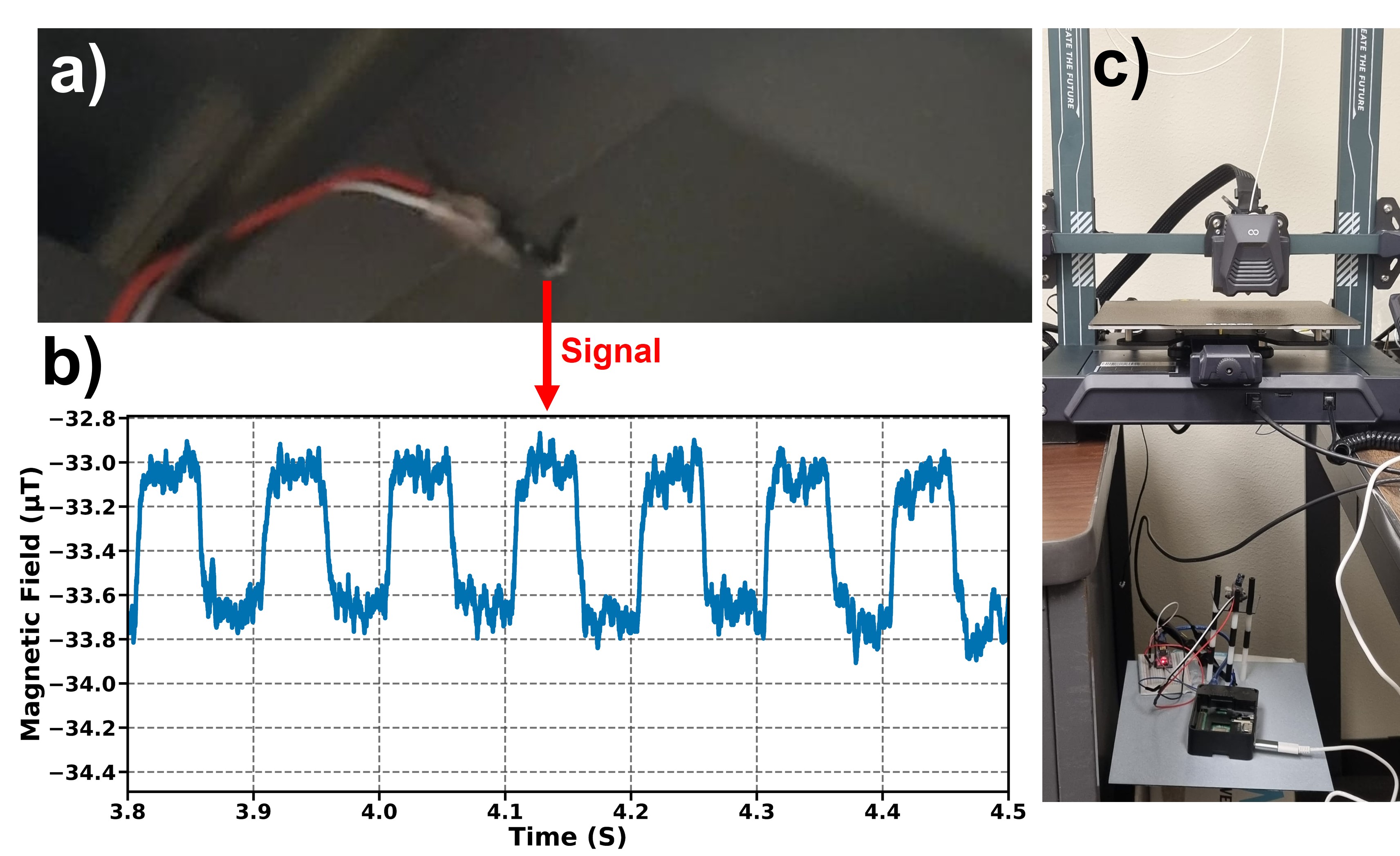}
\caption{(a) Sensor placement under the table. (b) Acquired magnetic signal from underneath the table. (c) Positioning the 3D printer between two tables to calculate the received signal from underneath.}

\label{fig:underSignal}
\end{figure}

Although the top of the printer gives the best results, placing a sensor there would be immediately noticeable. Therefore, we investigated a more practical scenario: \textbf{\textit{can the signal be detected from underneath the table on which the 3D printer sits?}} If so, this would be an ideal hiding spot, providing both good signal quality and remaining out of sight. Therefore, we placed the 3D printer between two tables with nothing underneath it and received the signal again, showing the Q-factor results from underneath the 3D printer in Figure~\ref{fig:snr_by_location}. As expected, due to symmetry, the Q-factor at the bottom of the 3D printer shows similar behavior to that at the top. Another valid question is what happens if the 3D printer is not placed in the middle of two tables and there is a surface under the 3D printer, as is common practice. Since magnetic fields can penetrate different materials, we encountered no issue receiving the signal on the magnetic sensor by placing it under the table, as shown in Figure~\ref{fig:underSignal}. Our table has a metal structure with a wooden surface on top. The relative magnetic permeabilities of common table materials — wood,  aluminum, and iron — are 0.99, 1.0, and 5000, respectively \cite{edwards2016foundations}. Since  wood and  aluminum are similar to air, we expect to receive a good signal up to 20 cm, as shown in Figure~\ref{fig:snr_by_location}. For materials with higher magnetic permeability, the field may be guided along the material, which could alter signal distribution. Depending on the geometry, this may either enhance or reduce the signal received by the sensor.

\section{Attack Method}
\label{sec:attackMethod}

As mentioned in the threat modeling section, our attack comprises two phases. In the first phase, we modify the firmware to transmit design files stored in the printer's memory through the heating bed's magnetic field. In the second phase, we place a smartphone or magnetometer sensor in the vicinity of the printer to capture and decode the transmitted data. In the following section, we will provide details on these two phases.

\subsection{Firmware Modification }
The firmware must be modified to achieve several key objectives. First, it reads a design file in G-code format from the printer's SD card memory. Next, each line of the G-code file is encoded into a sequence of binary bits. Finally, the digital signal is modulated into a voltage waveform that is transmitted through the heating bed. Since G-code files contain machine-specific metadata and auxiliary commands that are not essential to reconstructing the printed object, we focus primarily on transmitting motion and extrusion commands. Specifically, the firmware extracts the \(X\), \(Y\), \(Z\), and \(E\) parameters from the G1/G0 instructions, which correspond to nozzle position and filament extrusion amount, and converts them into integer representations for transmission.

The next challenge is determining how to transmit this information in a manner that is both fast and reliable. Achieving high data throughput requires careful consideration of several factors, including the encoding scheme and the bandwidth limitations of both the transmitter and receiver. These trade-offs are investigated in the following subsections.

\subsection{Modulation Method}
One important consideration for maximizing transmission speed is the choice of modulation  scheme. Traditional binary modulation represents each symbol using only two levels, whereas multi-level modulation increases data throughput by allowing each symbol to represent multiple bits. For example, PAM4 (4-Level Pulse Amplitude Modulation) uses four distinct voltage levels corresponding to 00, 01, 10, and 11, effectively doubling the number of bits transmitted per symbol compared to binary encoding. However, increasing the number of modulation levels also increases sensitivity to noise. As the spacing between adjacent signal levels decreases, the receiver becomes more susceptible to decoding errors. In the presence of sufficient noise, neighboring voltage levels may become indistinguishable.

This trade-off between transmission rate and noise tolerance is described by Shannon's theorem:
\begin{equation}
C = B \log_2(1 + \mathrm{SNR})
\end{equation}
where \(C\) is the channel capacity, \(B\) is the bandwidth, and \(\mathrm{SNR}\) is the signal-to-noise ratio. This relationship shows that the maximum achievable throughput depends on both the available bandwidth and the quality of the communication channel.

In our system, the practical bandwidth is constrained by
the receiver's ability to reliably resolve magnetic field
variations.

When the SNR is high, multi-level modulation becomes practical. For instance, if the signal amplitude is \(100~\mu\text{T}\) and the noise level is only \(1~\mu\text{T}\), intermediate signal levels such as \(25~\mu\text{T}\), \(50~\mu\text{T}\), and \(75~\mu\text{T}\) can still be distinguished reliably. In contrast, if the noise level increases to \(70~\mu\text{T}\) for the same signal amplitude, the signal levels overlap significantly, making reliable multi-level decoding infeasible.

The distance between the heating bed and the receiver  impacts channel SNR. As the receiver moves farther from the source, the magnetic field 
strength decreases, reducing the received signal amplitude and 
degrading the signal quality. Since our primary objective is to maximize transmission distance rather than peak throughput, maintaining robustness against noise is more important than maximizing bits per symbol. Therefore, binary modulation is preferred over multi-level modulation, as it provides greater noise tolerance.

\subsection{Transmission Rate}

The practical bandwidth of the communication channel
is limited by the receiver's ability to resolve individual
magnetic pulses. At 1~kHz, the receiver output exhibited
a DC-like response corresponding to approximately half
the peak magnetic field magnitude. Experimentally,
200~Hz was the highest frequency at which distinct
pulses were reliably observable under the evaluated
conditions.

\subsection{Encoding Scheme}
We extract only the \texttt{G0} and \texttt{G1} commands from the G-code file, since these commands build the object. \texttt{G0} moves the nozzle without extruding material, while \texttt{G1} moves the nozzle and extrudes material, so the sequence of \texttt{G1} moves deposits the layers that form the printed part.

The \texttt{G1} command is formatted as follows:
\begin{verbatim}
G1 X10 Y10 Z10 E10 F10
\end{verbatim}
\texttt{X}, \texttt{Y}, and \texttt{Z} set the direction of each move followed by the amount of motion. The \texttt{E} parameter specifies the extrusion amount and the \texttt{F} parameter specifies the speed of motion. On a 3D printer, an object is printed in a layer-by-layer fashion; therefore, for the $n$-th layer, there is a series of \texttt{G1 X10 Y10 E10 F10} commands that contain only two axes (\texttt{X}  and \texttt{Y}), an extrusion amount, and a speed value. Once the current layer is complete, a command such as \texttt{G1 Z1} is executed to advance to the next layer, after which X and Y coordinates resume. As a result, most commands contain \texttt{X} and \texttt{Y} components but not a \texttt{Z} component. Furthermore, Z values increment sequentially --- for example, \texttt{G1 Z0.3}, \texttt{G1 Z0.6}, \texttt{G1 Z0.9} --- corresponding to moving the nozzle to a height of 0.3\,mm, then 0.6\,mm, then 0.9\,mm. Given this information, the question becomes: \textbf{\textit{How can we efficiently utilize the limited channel
bandwidth while preserving as much design information
as possible?}} Since \texttt{X} and \texttt{Y} coordinates are the most important, we simply extract these positions and convert them to integers. Given that the accuracy of a 3D printer is approximately 0.1\,mm on the XY plane, we retain only the first decimal digit. For a common 3D printer, the bed size is $220\,\text{mm} \times 220\,\text{mm}$, so the data range is 0 to 220.0. To convert this to an integer representation, we multiply by 10, giving a maximum value of 2200. The number of bits required to represent this is determined by:
\begin{equation}
    \lceil \log_2(2200) \rceil = 12 \text{ bits}
\end{equation}
Therefore, we need \textbf{12 bits} for the \texttt{X} coordinate and \textbf{12 bits} for the \texttt{Y} coordinate. Since 12 bits cover the range from 0 to $2^{12} - 1 = 4095$, the remaining capacity beyond the maximum value of 2200 is reserved for future use and larger print bed sizes. For the \texttt{Z} (layer) component, as discussed, the Z component does not occur together with the X and Y components. Therefore, we use a single bit to indicate whether the current command contains a Z location or not. If this bit is set, we use the 12 bits of the \texttt{X} data field to hold the Z-axis value. To convert the Z location into an integer, we multiply the original Z location by 20, since the minimum Z-layer resolution is 0.05\,mm.

\begin{figure}[!t]
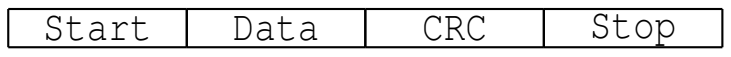

\centering
\footnotesize
\begin{bytefield}[bitwidth=4.2em, bitheight=2.0ex, endianness=little]{4}
    \bitbox{1}{\texttt{Start}}
    \bitbox{1}{\texttt{Data}}
    \bitbox{1}{\texttt{CRC}}
    \bitbox{1}{\texttt{Stop}}
\end{bytefield}
\caption{High-level frame structure: start bit, data payload, CRC-8 checksum, and stop bit.}
\label{fig:frame-overview}
\end{figure}

Similarly, we retain one bit for the extrusion value (\texttt{E}): if filament is being extruded, we send a \texttt{1}, and if the \texttt{G1} command does not extrude anything (equivalent to a \texttt{G0} move), we send a \texttt{0}. During reconstruction, a bit value of \texttt{1} produces a solid line, while a \texttt{0} produces no visible output. To further optimize transmission, we omit the feedrate (\texttt{F}). Although the feedrate is important for the printing process itself, it carries no design information. Another important aspect when transmitting a signal is the error detection method. To do so, we used the CRC-8 (Cyclic Redundancy Check, 8-bit) error detection method. CRC-8 is a checksum-based error detection technique commonly used in embedded systems and serial communication protocols. It works by treating the transmitted data as a binary polynomial and dividing it by a fixed generator polynomial; the remainder of this division becomes an 8-bit checksum that is appended to the data before transmission. On the receiving end, the same calculation is performed on the received data, and the resulting checksum is compared to the one that was transmitted. If the two values match, the packet is assumed to be error-free \cite{crc}. CRC-8 is well suited for this application because it requires minimal computational overhead, making it efficient for low-bandwidth, real-time transmission, while still providing reliable detection of common transmission errors such as bit flips caused by noise. As in the UART protocol, we use start and stop bits. We represent the start bit as a 0 and the stop bit as a 1. Our bit field diagram is shown in Figure~\ref{fig:frame-overview}, our data diagram is shown in Figure~\ref{fig:packet}, and the data transmission algorithm is shown in Algorithm~\ref{alg:firmware} in Appendix~\ref{app:firmware}.

\begin{figure}[!t]
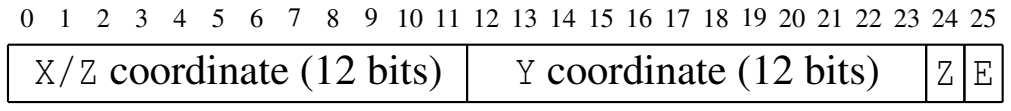

\centering
\footnotesize
\begin{bytefield}[bitwidth=0.9em, bitheight=3.0ex, endianness=little]{26}
    \bitheader{0-25} \\
    \bitbox{12}{\texttt{X/Z} coordinate (12 bits)} 
    \bitbox{12}{\texttt{Y} coordinate (12 bits)} 
    \bitbox{1}{\texttt{Z}}
    \bitbox{1}{\texttt{E}}
\end{bytefield}
\caption{Packet encoding scheme for G-code motion data. The \texttt{X} and \texttt{Y} fields carry the scaled coordinate values (0--2200). The \texttt{Z} bit indicates whether a Z-layer value is present; if set, the first 12 bits (normally used for \texttt{X}) instead carry the \texttt{Z} data. The \texttt{E} bit indicates extrusion (0 = no extrusion, 1 = extrusion). Total packet size: 26 bits.}
\label{fig:packet}
\end{figure}

\vspace{-5pt}
\subsection{Receiving and Decoding Magnetic Information}
\label{sec:decoder}
The receiver thresholds the magnetometer samples at the midpoint between their 5th and 95th percentiles, which separates the heater-on and heater-off levels without a fixed calibration constant. The first edge after the initial idle period marks the start of data. A least-squares line fitted to all subsequent edges, with each edge index rounded to the nearest bit, gives the bit period $T$ and start time $t_0$. Each bit is sampled at the centre of its interval, $t_0 + (i+0.5)T$.

Frames are 36 bits: a start bit (0), a 12-bit X/Z field, a 12-bit Y field, a Z flag, an E flag, an 8-bit CRC, and a stop bit (1). Multi-bit fields are sent least-significant bit first. The CRC-8 uses polynomial 0x07 over the 26 data bits, zero-padded to 32 bits and packed as four little-endian bytes. 

\begin{figure}[b]
  \centering
  \includegraphics[width=0.8\columnwidth]{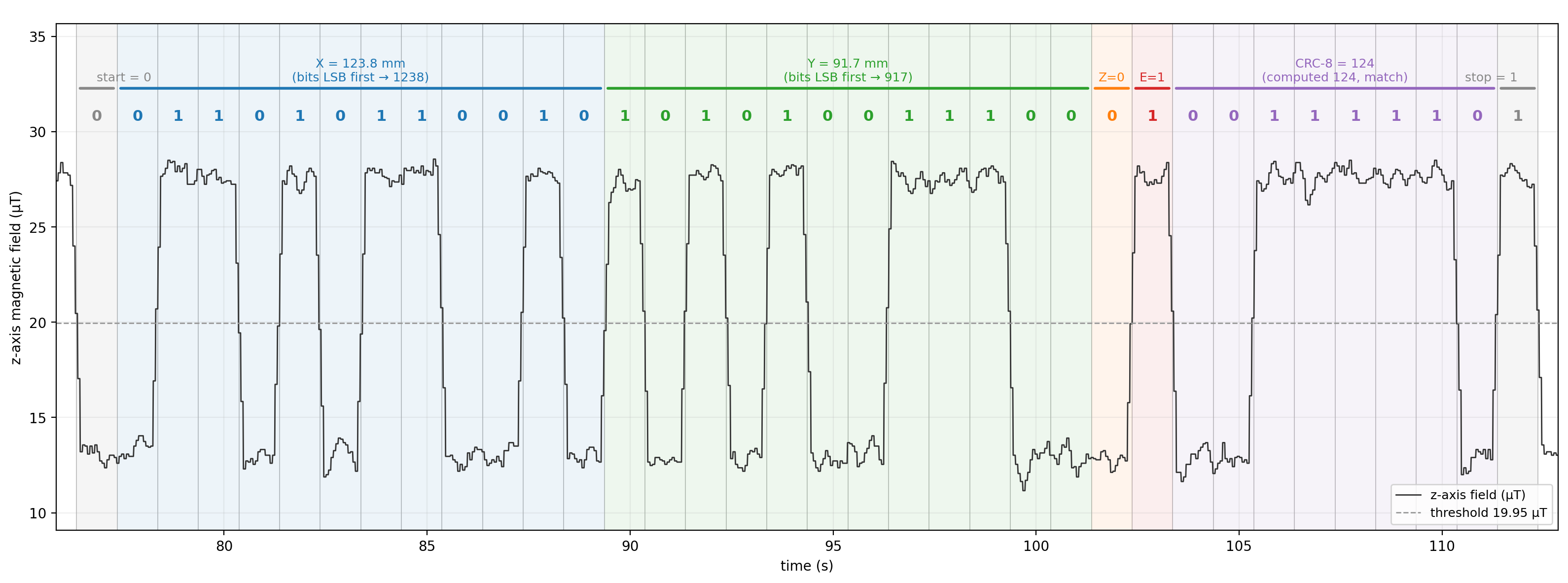}
  \caption{One decoded frame recorded with a Samsung Galaxy S21 FE placed underneath the printer. The dashed line is the detection threshold. Each received bit is labelled above its interval. The X/Z field decodes to 123.8\,mm, the Y field to 91.7\,mm, the Z flag is 0, the E flag is 1, and the CRC-8 field (124) matches the value computed from the 26 data bits.}
  \label{fig:frameBits}
\end{figure}

Figure~\ref{fig:frameBits} shows one decoded frame on the received signal. Each bit is labelled above its interval, and the decoded field values are shown above each group of bits.

\section{Real-World Experiment}
\label{sec:realworld}

\begin{figure}[!b]
\centering
\includegraphics[width=1\linewidth]{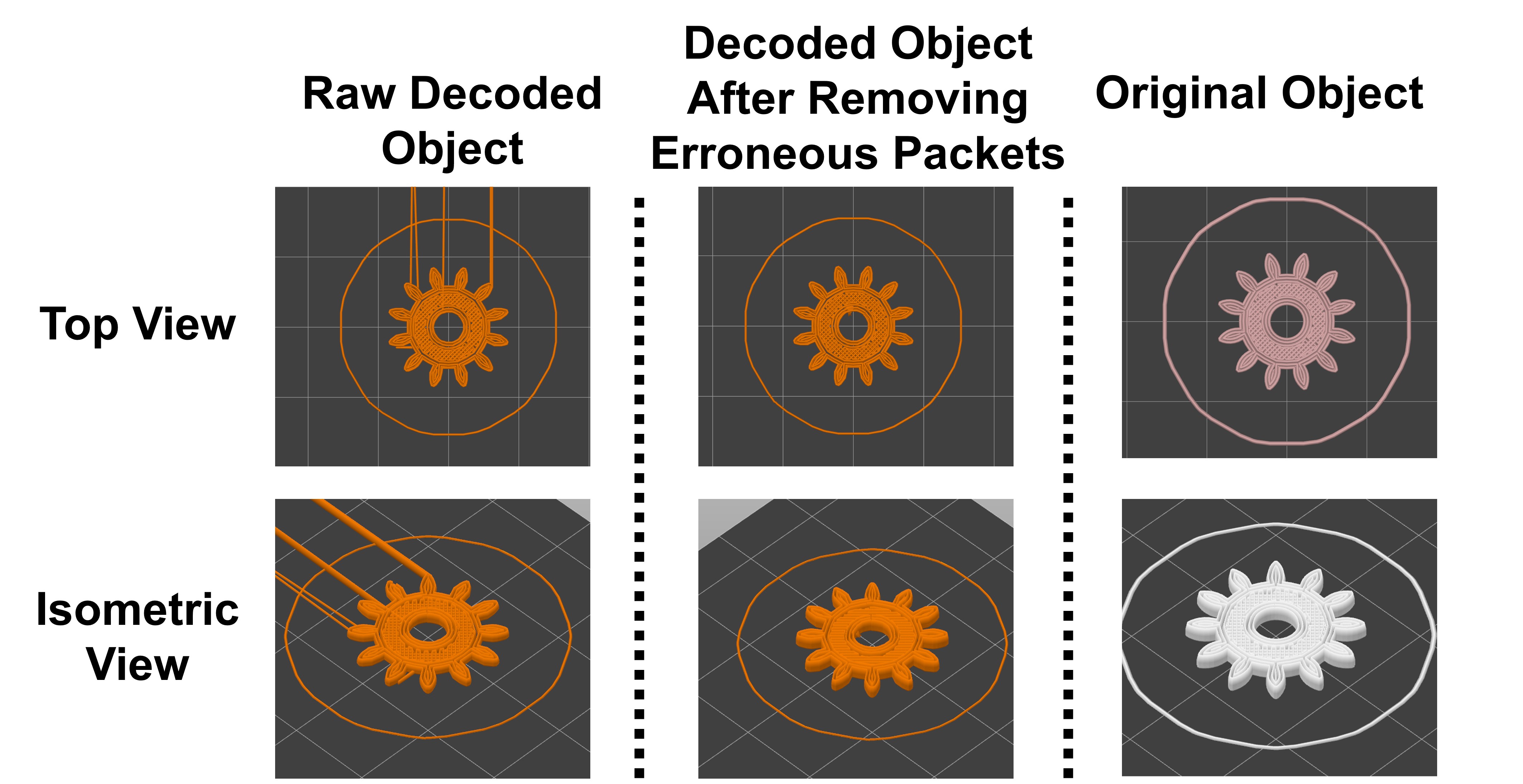}
\caption{G-code reconstruction results for a gear object. (Left) Raw decoded G-code showing the presence and effect of erroneous packets causing large positional jumps. (Center) Decoded object after removing erroneous packets, demonstrating successful reconstruction of the gear geometry. (Right) Original G-code reference object. Top and bottom rows show the same objects from two different views.}

\label{fig:decodedGear}
\end{figure}

To showcase the effectiveness of our covert channel, we
transmitted a gear specimen with 7 layers. The sensor was
placed on the side of the heating bed at a distance of 8\,cm.
The transmission rate was 150\,bits/s, and it took
approximately 16 minutes to transmit the signal. As shown in
Figure~\ref{fig:decodedGear}, bit decoding errors introduced
geometric distortions in the raw reconstructed object.
The total transmission statistics are shown in
Table~\ref{tab:transmissionStats}.

The command-level error rate was 0.17\%. These errors
caused sudden spikes in the raw decoded object
(Figure~\ref{fig:decodedGear}, left). During post-processing,
erroneous frames are identified using CRC-8 validation,
and their corresponding motion commands are discarded.
The original G-code is used solely as ground truth for
accuracy evaluation and is not required for error detection
or removal. After the erroneous commands are removed, the
reconstructed object (Figure~\ref{fig:decodedGear}, middle)
closely resembles the original geometry. Since discarded
commands may introduce localized geometric deviations,
we quantitatively evaluate the reconstruction accuracy
in the following subsection.

\begin{table}[!t]
\caption{Transmission Statistics for the Gear Specimen}
\begin{center}
\begin{tabular}{|l|c|c|}
\hline
\textbf{Metric} & \textbf{Count} & \textbf{Percentage} \\
\hline
Total lines & 3605 & -- \\
\hline
Matches & 3599 & 99.83\% \\
\hline
Errors & 6 & 0.17\% \\
\hline
\end{tabular}
\label{tab:transmissionStats}
\end{center}
\end{table}

The reported command-level error rate corresponds specifically
to the gear reconstruction experiment and is distinct from
the BER and FER measurements obtained in the separate
distance-based evaluation presented in
Section~\ref{sec:berDistance}. Although both experiments
include a receiver distance of 8\,cm, their transmitted
command sequences and experimental objectives differ.

\subsection{Geometric Reconstruction Accuracy}
\label{sec:geometricAccuracy}

Although the command-level error rate quantifies the reliability
of data transmission, it does not directly represent the
geometric accuracy of the reconstructed object. Therefore,
we quantitatively evaluated the geometric similarity between
the original and reconstructed gear specimens using Chamfer
Distance (CD), Hausdorff Distance (HD), Intersection over
Union (IoU), Dice Similarity Coefficient (DSC), and
dimensional error.

For the distance-based metrics, the deposited toolpaths
were sampled at intervals of at most 0.05\,mm, excluding
non-extruding movements. For IoU and DSC, the deposited
toolpaths were represented using an assumed extrusion width
of 0.4\,mm, and the geometric overlap was evaluated across
corresponding layers. No geometric alignment or scaling
was performed.

\subsubsection{Chamfer Distance}

Chamfer distance measures the average geometric deviation
between two point sets based on their nearest-neighbor
distances. Let $P$ and $Q$ represent the sampled points
of the original and reconstructed toolpaths, respectively.
The nearest-neighbor distance from a point $p$ to a point
set $Q$ is defined as:
\begin{equation}
d(p,Q) = \min_{q\in Q}\|p-q\|_2.
\end{equation}

The symmetric Chamfer distance is then calculated as:
\begin{equation}
\mathrm{CD}(P,Q) =
\frac{1}{2}\left(
\frac{\sum_{p\in P}d(p,Q)}{|P|}
+
\frac{\sum_{q\in Q}d(q,P)}{|Q|}
\right).
\end{equation}
A smaller Chamfer distance indicates greater overall
geometric similarity, with zero representing identical
sampled geometries.

\subsubsection{Hausdorff Distance}

Unlike Chamfer distance, which measures average deviation,
Hausdorff distance quantifies the worst-case geometric
deviation between two point sets. It is defined as:
\begin{equation}
\mathrm{HD}(P,Q) = \max\left\{
\max\nolimits_{p\in P} d(p,Q),
\max\nolimits_{q\in Q} d(q,P)
\right\}.
\end{equation}
This metric is particularly useful for identifying localized
geometric distortions caused by erroneous commands, which
may not be adequately reflected in average-distance metrics.

\subsubsection{Intersection over Union (IoU)}

IoU measures the spatial overlap between the original and
reconstructed geometries. Let $A$ and $B$ represent the
occupied regions of the original and reconstructed
toolpaths, respectively. IoU is calculated as:
\begin{equation}
\mathrm{IoU}(A,B) =
\frac{|A\cap B|}{|A\cup B|}\times 100\%.
\end{equation}

Here, $|A\cap B|$ represents the shared occupied area,
while $|A\cup B|$ represents the total area occupied
by either geometry, aggregated across corresponding
layers. An IoU of 100\% indicates complete spatial
overlap, whereas 0\% indicates no overlap.

\subsubsection{Dice Similarity Coefficient (DSC)}

The Dice similarity coefficient measures geometric
overlap by comparing twice the shared occupied area
with the sum of the occupied areas of both geometries:
\begin{equation}
\mathrm{DSC}(A,B) =
\frac{2|A\cap B|}{|A|+|B|}\times 100\%.
\end{equation}
Similar to IoU, a Dice coefficient of 100\% represents
complete geometric overlap. Both metrics characterize
spatial similarity but use different normalization
methods.

\subsubsection{Dimensional Error}

To evaluate the preservation of the overall object
dimensions, we calculated the relative dimensional error
along each coordinate axis:
\begin{equation}
\epsilon_i =
\frac{|D_i^{\mathrm{rec}}-D_i^{\mathrm{orig}}|}
{D_i^{\mathrm{orig}}}\times 100\%,
\end{equation}
where $i\in\{X,Y,Z\}$ denotes the coordinate axis,
and $D_i^{\mathrm{orig}}$ and $D_i^{\mathrm{rec}}$
represent the original and reconstructed toolpath
dimensions, respectively. Each dimension is calculated
as the difference between the maximum and minimum
coordinates along the corresponding axis.

\subsubsection{Results}

As shown in Table~\ref{tab:geometricAccuracy}, after
post-processing and removal of erroneous commands, the
Chamfer distance decreased from 6.2389\,mm to 0.0222\,mm,
while the Hausdorff distance decreased from 195.5774\,mm
to 0.2486\,mm. Furthermore, the IoU increased from
82.70\% to 95.33\%, and the Dice similarity coefficient
increased from 90.53\% to 97.61\%. The post-processed
geometry exhibited a dimensional error of approximately
0.21\% along both the X and Y axes, with no observed
difference in the Z span.

These results demonstrate that the post-processed
reconstruction preserves the geometry of the original
toolpath with high fidelity, achieving an average
symmetric geometric deviation of approximately
22.2\,$\mu$m. These metrics characterize the geometric
fidelity of the reconstructed toolpaths.

\begin{table}[!t]
\centering
\caption{Geometric Similarity Between the Original
and Reconstructed Gear Toolpaths}
\label{tab:geometricAccuracy}
\footnotesize
\begin{tabular}{lcc}
\toprule
\textbf{Metric} & \textbf{Raw} & \textbf{Processed} \\
\midrule
Chamfer distance (mm)   & 6.2389   & 0.0222 \\
Hausdorff distance (mm) & 195.5774 & 0.2486 \\
IoU (\%)               & 82.70    & 95.33 \\
Dice coefficient (\%)  & 90.53    & 97.61 \\
X dimension error (\%) & 0.21     & 0.21 \\
Y dimension error (\%) & 640.44   & 0.21 \\
Z span error (\%)      & 0.00     & 0.00 \\
\bottomrule
\end{tabular}
\end{table}

\section{Additional Experimental Evaluation}
\label{sec:additionalEvaluation}

\subsection{Smartphone-Based Reception}
\label{sec:smartphoneRx}

To validate the feasibility of using a commodity receiver rather than a dedicated magnetic sensor, we repeated the end-to-end attack at 1\,bit/s using the built-in magnetometer of a Samsung Galaxy S21 FE smartphone. A logging application recorded the three-axis magnetic field at a fixed interval of 0.01\,s, corresponding to a logging rate of 100\,Hz. We note that the phone's magnetometer hardware itself updates at a lower native rate of approximately 16.7\,Hz (every $\approx$0.06\,s), with the logging application holding and repeating the last reported value between hardware updates.

We transmitted a key-shaped specimen to demonstrate the attack, placing the phone underneath the printer to validate reception through the table surface in a realistic, concealed configuration. The full transmission took approximately 15 minutes. 

\begin{figure}[!t]
\centering
\includegraphics[width=0.5\linewidth]{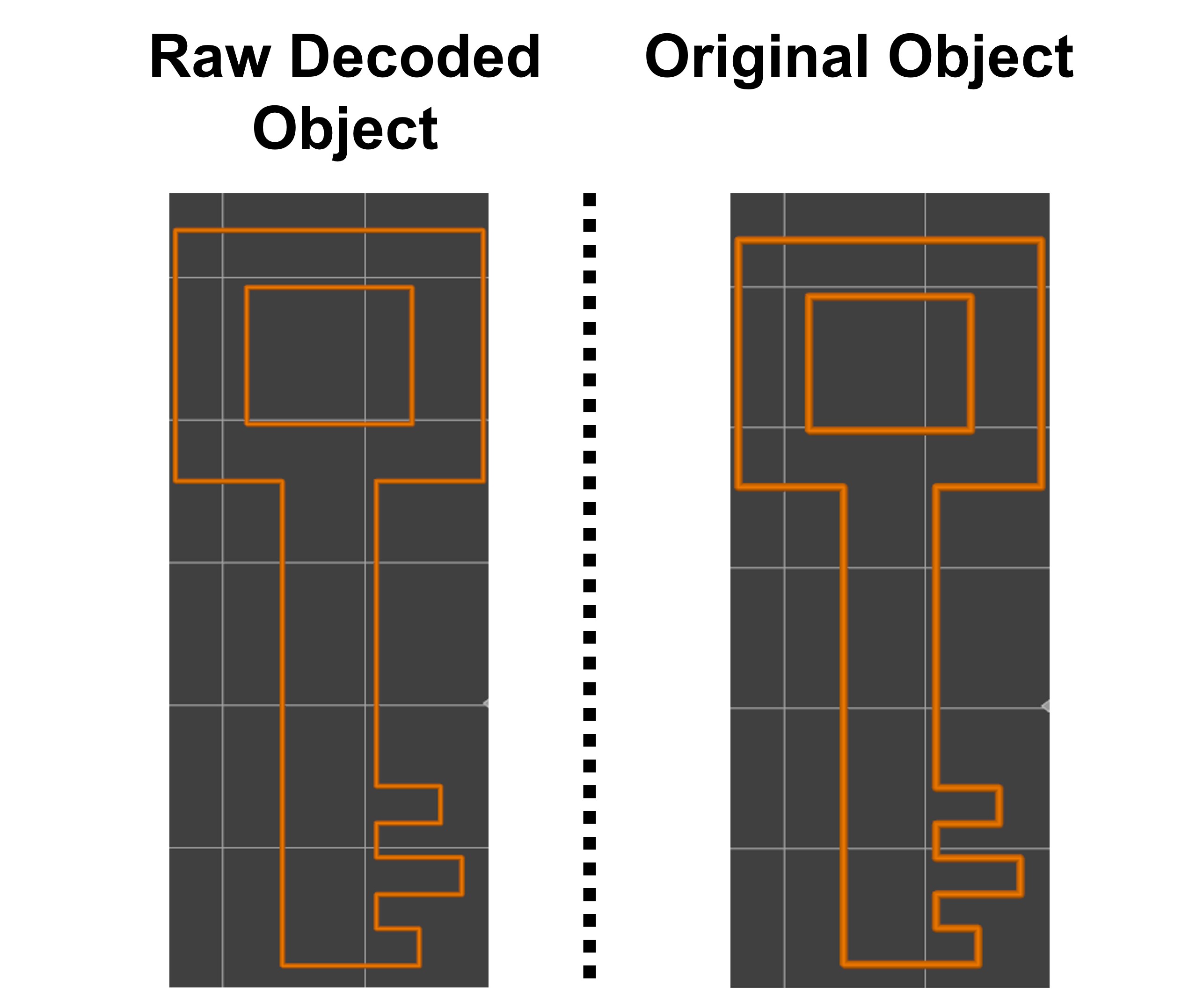}
\caption{Key specimen reconstructed using a commodity smartphone magnetometer (Samsung Galaxy S21 FE), placed underneath the printer, as the receiver.}
\label{fig:phoneDecodedKey}
\end{figure}

As shown in Figure~\ref{fig:phoneDecodedKey}, the raw decoded shape  matches the original key geometry. This result confirms that an unmodified, commodity smartphone magnetometer, placed underneath the printer, is sufficient to receive and decode the heating-bed covert channel without any dedicated sensing hardware, strengthening the practicality of the threat model described in Section~\ref{sec:threat}.

\subsection{Bit and Frame Error Rates Versus Sensor Height}
\label{sec:berDistance}

To evaluate the reliability of the magnetic covert channel 
over distance, we conducted an experiment using the 
ALT021-10E-EVB02 TMR magnetic sensor described in 
Section~\ref{sec:magneticreceiver}. The transmitted test
specimen consisted of a $3 \times 3$ grid of coordinate 
points, with a transmission rate of 150\,bits/s.
The sensor was positioned at vertical heights ranging
from 4 to 31\,cm above the heating bed. At each height,
a total of 198 frames, corresponding to 7,128 bits,
were evaluated.
At each height, we measured the bit error 
rate (BER) and frame error rate (FER), defined as
\begin{equation}
    \mathrm{BER} = \frac{N_{\mathrm{erroneous\,bits}}}
    {N_{\mathrm{transmitted\,bits}}} \times 100\%
\end{equation}
\begin{equation}
    \mathrm{FER} = \frac{N_{\mathrm{erroneous\,frames}}}
    {N_{\mathrm{transmitted\,frames}}} \times 100\%
\end{equation}

\begin{figure}[!t]
    \centering
    \subfloat[BER\label{fig:measuredBER}]{
        \includegraphics[width=0.48\linewidth]
        {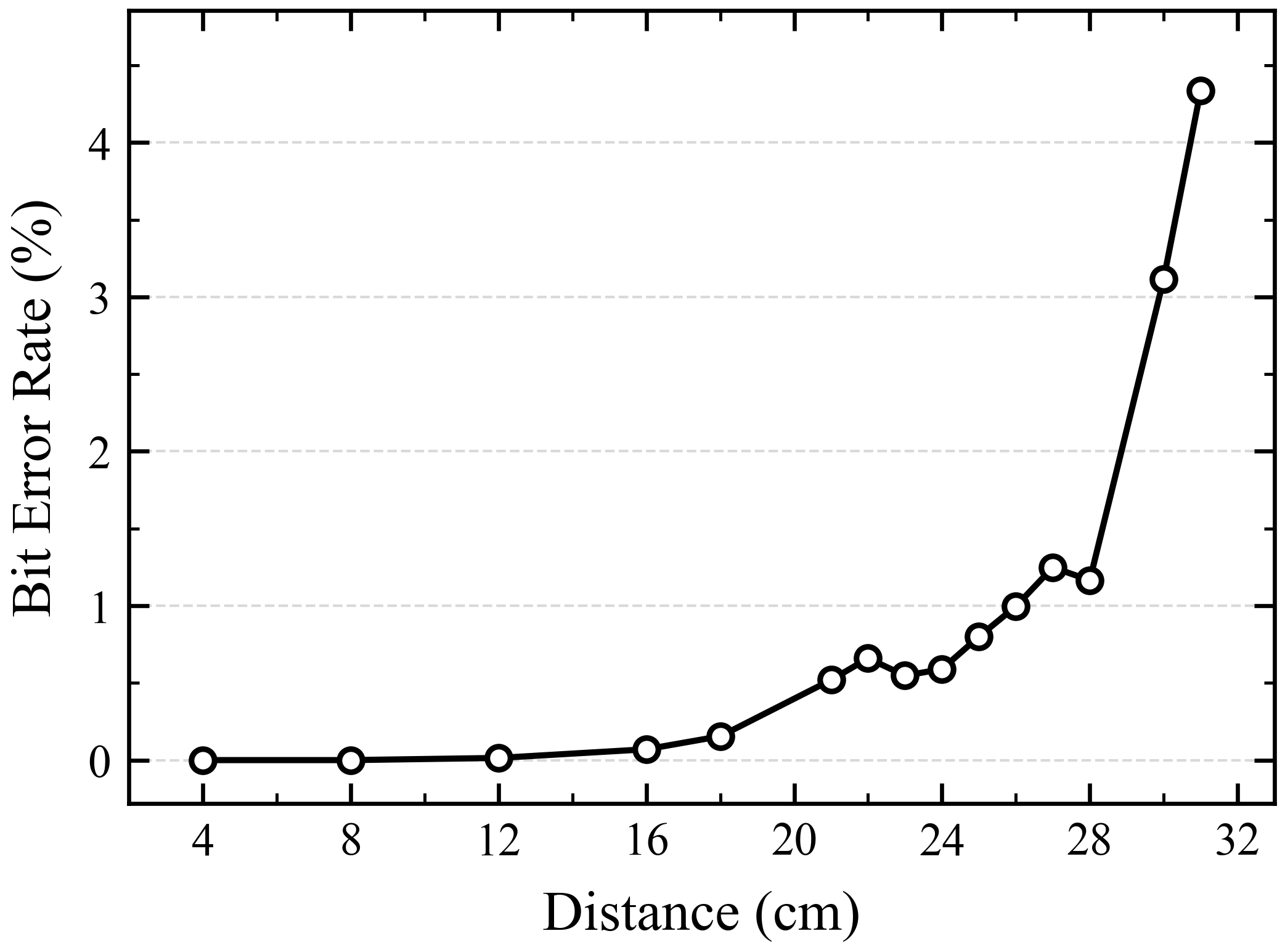}}\hfill
    \subfloat[FER\label{fig:measuredFER}]{
        \includegraphics[width=0.48\linewidth]
        {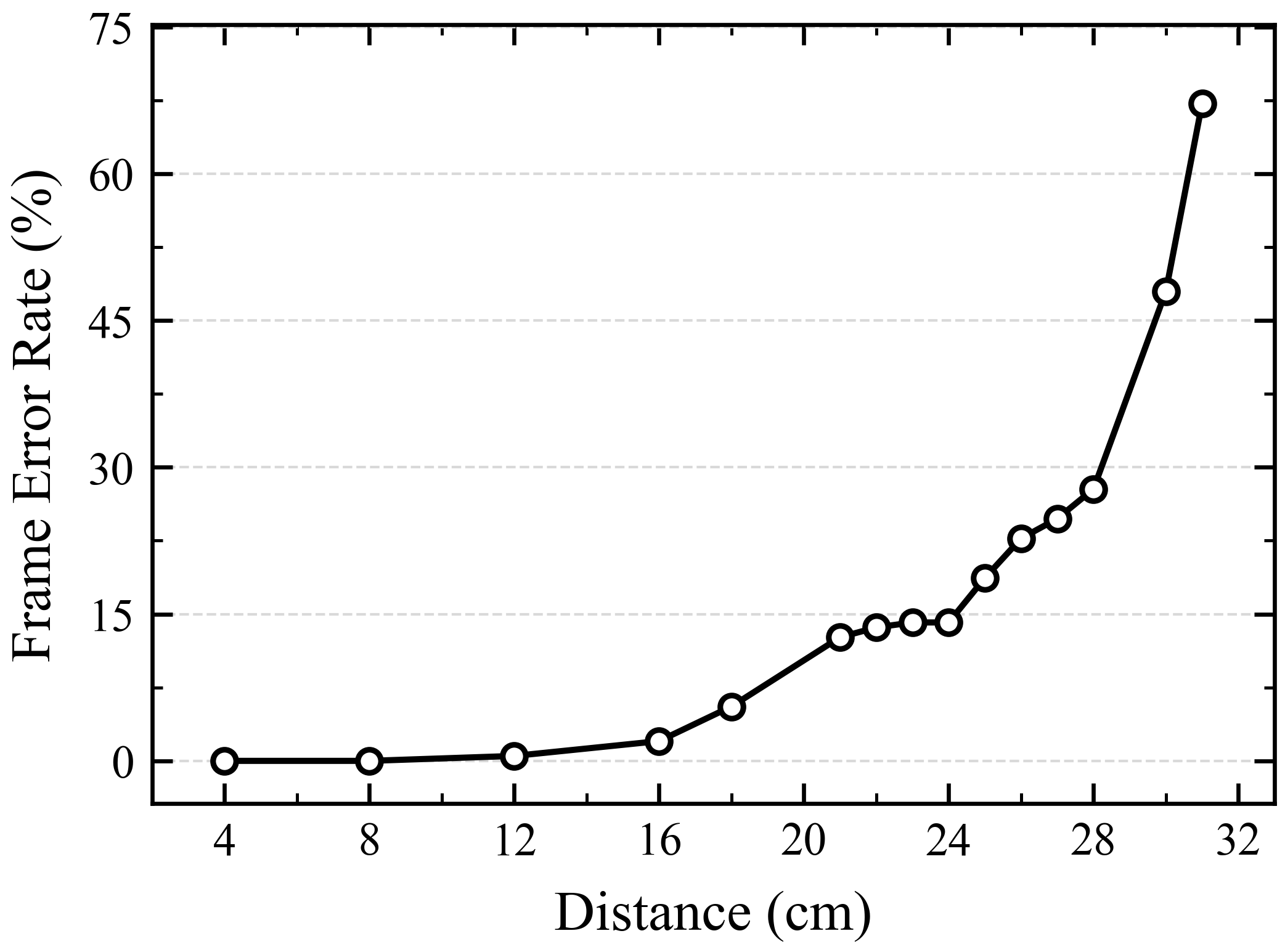}}
    \caption{Measured bit error rate (BER) and frame 
    error rate (FER) as functions of the vertical height 
    of the ALT021-10E-EVB02 magnetic sensor above 
    the heating bed.}
    \label{fig:measuredErrors}
\end{figure}

As shown in Figure~\ref{fig:measuredErrors}(a), the BER 
remains nearly zero at heights up to 12\,cm and gradually 
increases with sensor height, reaching approximately 0.5\% 
at 21\,cm and 1\% at 26\,cm. Beyond 28\,cm, the BER 
increases sharply, reaching approximately 4.3\% at 31\,cm.

Figure~\ref{fig:measuredErrors}(b) presents the corresponding 
FER. No frame errors were observed at heights of 4 and 
8\,cm. The FER increases to approximately 5.5\% at 18\,cm, 
14\% at 24\,cm, and 28\% at 28\,cm. At 31\,cm, 
the FER reaches approximately 67\%.

The FER increases more substantially than the BER because 
a single erroneous bit can invalidate an entire 36-bit 
frame. These results demonstrate the degradation of 
communication reliability with increasing vertical 
separation between the magnetic sensor and the heating 
bed, consistent with magnetic field attenuation and the 
reduction in signal quality discussed in the previous 
sections.

\subsection{Second Printer Evaluation}
\label{sec:secondPrinter}

To evaluate the applicability of MagWhisper3D across different
3D printer platforms, we conducted an additional experiment
using a Creality Ender-3 V3 SE. This experiment investigates
whether magnetic data transmission can be achieved on a
different printer platform and whether the transmitted
signals can be recovered without a direct line of sight
between the printer and the receiver.

\textbf{Experimental Setup.}
The 3D printer was placed on a table, while a smartphone
was placed inside a drawer beneath the table, directly below
the printer. This setup represents a practical scenario in
which the receiver can be concealed from the printer operator.
The smartphone's built-in magnetometer was used to record
the emitted magnetic signals. The transmission rate was set
to 2 bits/s.

\textbf{Results.}
In this standalone cross-platform validation experiment,
the printer transmitted a sequence of 28 frames, each
consisting of 36 bits, for a total of 1,008 transmitted
bits. All transmitted frames were successfully recovered
without observed bit or frame errors, and all recovered
frames passed CRC-8 verification. The recovered coordinates
matched the corresponding original coordinates at the
encoding resolution of 0.1\,mm. 

These results demonstrate that MagWhisper3D is not limited
to a single printer platform. Moreover, successful data
recovery with the smartphone concealed inside a drawer
demonstrates the feasibility of magnetic data exfiltration
through physical obstructions without requiring a direct
line of sight between the transmitter and the receiver.

\subsection{Comparison with Prior Work}
\label{sec:comparison}

Table~\ref{tab:relatedWorkComparison} compares MagWhisper3D
with existing physical information leakage attacks targeting
additive manufacturing systems. Prior approaches primarily
exploit acoustic, magnetic, vibration, optical, or power
side-channel emissions generated during active printing.
In contrast, MagWhisper3D employs the heating bed as a
firmware-controlled magnetic covert channel, enabling
information leakage independently of active printing. To characterize the practical requirements of each approach,
we classify receiver-side access requirements into two
levels: \textit{medium} and \textit{high}. Medium access
involves a single receiving device without requiring
physical contact or electrical access to the printer.
High access involves multiple receiving devices,
multimodal sensing, physical contact, or electrical
instrumentation. These classifications reflect
receiver-side requirements rather than overall
attack complexity. Under this classification, MagWhisper3D has a medium
receiver-side access requirement, as it requires proximity
to the printer but neither physical contact nor line of
sight. Unlike multimodal approaches, it requires only
a single magnetic sensing modality. The reported
evaluation metrics in Table~\ref{tab:relatedWorkComparison}
are not directly comparable due to differences in
experimental configurations, test geometries, and
evaluation criteria. MTE denotes Mean Tendency Error.

In terms of reconstruction performance, MagWhisper3D
achieves 99.83\% command-level agreement, compared with
the 98.89\% command-level reconstruction accuracy reported
by Jamarani et al., despite requiring only a single
magnetic sensing device rather than two smartphones.
The reported command-level agreement is also numerically
higher than the reconstruction accuracy of 99\% reported
by Gatlin et al. and the average accuracy of 90.87\%
reported by Chattopadhyay et al., although these studies
employ different evaluation metrics. Furthermore,
MagWhisper3D achieves 95.33\% IoU and 97.61\% DSC,
demonstrating high geometric reconstruction fidelity.
These results highlight the ability of MagWhisper3D
to achieve competitive reconstruction performance with
reduced receiver-side hardware requirements and without
relying on active printing.

\begin{table*}[!t]
\centering
\caption{Comparison of MagWhisper3D with prior physical
information leakage attacks in additive manufacturing.}
\label{tab:relatedWorkComparison}
\scriptsize
\setlength{\tabcolsep}{4pt}
\renewcommand{\arraystretch}{1.2}

\begin{tabularx}{\textwidth}{
    @{}
    >{\raggedright\arraybackslash}p{2.05cm}
    >{\raggedright\arraybackslash}p{1.85cm}
    >{\raggedright\arraybackslash}p{1.65cm}
    c
    >{\raggedright\arraybackslash}X
    >{\raggedright\arraybackslash}X
    @{}
}
\toprule
\textbf{Work} &
\textbf{Channel} &
\textbf{Receiver} &
\textbf{Access Level} &
\textbf{Reported Evaluation Metrics} &
\textbf{Limitations} \\
\midrule

Al Faruque et al.~\cite{acoustical2016acoustic}
& Acoustic
& Microphone
& Medium
& 78.35\% average axis prediction accuracy;
17.82\% average length prediction error
& Acoustic interference; active printing \\

Song et al.~\cite{magneticsong2016my}
& Acoustic, magnetic
& Smartphone
& High
& 5.87\% MTE for regular designs;
9.67\% MTE for complex designs
& Multimodal sensing; active printing \\

Chhetri et al.~\cite{chhetri2019tool}
& Acoustic, electromagnetic, vibration, power
& Multiple sensors
& High
& Up to 39\% improvement in G/M-code recovery success
& Compiler modification; complex acquisition \\

Sta\'nczak et al.~\cite{vibration}
& Vibration
& Accelerometer
& High
& 0.06--4.70\% dimensional error across tested segments
& Mechanical coupling; active printing \\

Gatlin et al.~\cite{power_attack}
& Power
& Electrical probes
& High
& 99\% reconstruction accuracy
& Electrical instrumentation; active printing \\

Chattopadhyay et al.~\cite{chattopadhyay2025oneoptical}
& Optical
& Camera
& Medium
& 90.87\% average accuracy using an equivalence metric
& Visual obstruction; active printing \\

Ghazi Asgar and Reddy~\cite{asgar2026quietprint}
& Acoustic
& Laptop microphone
& Medium
& Shape reconstruction demonstrated;
numerical baseline accuracy not reported
& Prior knowledge of printing parameters;
active printing \\

Jamarani et al.~\cite{jamarani2026non}
& Acoustic, magnetic
& Two smartphones
& High
& 98.89\% command-level reconstruction accuracy
& Multiple devices; multimodal processing;
active printing \\

\midrule

\textbf{MagWhisper3D (Ours)}
& Heating-bed magnetic
& Single magnetometer or smartphone
& Medium
& 99.83\% command agreement;
95.33\% IoU; 97.61\% DSC
&  Firmware compromise \\

\bottomrule
\end{tabularx}
\end{table*}

\section{Limitations and Future Work}
\label{sec:limitations}

Our evaluation covers two commercially available 3D printer models. However, other printers may differ in heating bed geometry, driver circuitry, and PWM control, which could affect emission strength and detectability. We demonstrated a transmission rate of 150\,bits/s using the dedicated magnetic sensor, while smartphone-based reception was evaluated at 1--2\,bits/s. The observed magnetometer update rate of approximately
16.7\,Hz on the tested smartphone limits its achievable
reception rate. However, magnetometer update rates may
vary across smartphone models, and devices supporting
higher update rates may enable higher reception rates.
The practical applicability of the proposed channel depends
on the size of the transmitted design representation, the
receiver's supported data rate, and the available transmission
duration. Although smartphone-based reception demonstrates
the feasibility of using commodity magnetic sensing hardware,
its lower reception rate substantially limits the amount of
design information that can be recovered within a given
idle period. 

Future work could investigate higher transmission rates
using faster sensing hardware and evaluate the feasibility
of transmission during active printing without introducing
interference or degrading print quality.

\section{Conclusion}
\label{sec:Conclusion}

In this work, we introduced a novel magnetic covert channel that exploits
the heating bed of a 3D printer to covertly exfiltrate intellectual
property. We characterized the magnetic emissions of the heating bed
through analytical modeling, COMSOL simulations, and real-world
measurements. Across all experimental evaluations, we transmitted
more than 3,800 motion commands, corresponding to over 136,000 bits,
under various receiver placements and operating conditions.
Our experimental results demonstrated successful geometric
reconstruction with high fidelity using only a single magnetic sensor.
Furthermore, our distance-based evaluation demonstrated reliable
reception at short distances, with communication reliability
gradually decreasing as the receiver distance increased.

We also demonstrated the feasibility of using a commodity smartphone
magnetometer as a receiver and validated the proposed channel across
different commercially available 3D printer platforms. These findings
highlight the security risks associated with firmware-controlled
magnetic emissions and the importance of considering physical
information leakage when assessing intellectual property protection
in additive manufacturing systems.

\clearpage

\bibliographystyle{plain}
\bibliography{refs}

@article{baumann2017model,
author = {Baumann, F W and Ludwig, T and {Darwin Abele}, N and Hoffmann, S and Roller, D},
journal = {Smart and Sustainable Manufacturing Systems},
number = {1},
pages = {142--152},
publisher = {ASTM International},
title = {{Model-Data Streaming for Additive Manufacturing Securing Intellectual Property}},
volume = {1},
year = {2017}
}

@article{debroy2018additive,
author = {DebRoy, Tarasankar and Wei, Huiliang L and Zuback, James S and Mukherjee, Tuhin and Elmer, John W and Milewski, John O and Beese, Allison Michelle and de Wilson-Heid, A and De, Amitava and Zhang, Wei},
journal = {Progress in materials science},
pages = {112--224},
publisher = {Elsevier},
title = {{Additive manufacturing of metallic components--process, structure and properties}},
volume = {92},
year = {2018}
}

@article{tiwari2020cybersecurity,
author = {Tiwari, Akash and {Narasimha Reddy}, A L and {S. Bukkapatnam}, Satish T},
journal = {Smart and Sustainable Manufacturing Systems},
number = {3},
pages = {324--329},
publisher = {ASTM International},
title = {{Cybersecurity assurance in the emerging manufacturing-as-a-service (MaaS) paradigm: A lesson from the video streaming industry}},
volume = {4},
year = {2020}
}

@article{prashar2023additive,
author = {Prashar, Gaurav and Vasudev, Hitesh and Bhuddhi, Dharam},
journal = {International Journal on Interactive Design and Manufacturing (IJIDeM)},
number = {5},
pages = {2221--2235},
publisher = {Springer},
title = {{Additive manufacturing: expanding 3D printing horizon in industry 4.0}},
volume = {17},
year = {2023}
}

@misc{MarlinFirmware,
author = {MarlinFirmware},
booktitle = {Marlin Firmware},
title = {{Home}},
url = {https://marlinfw.org/}
}

@article{tofail2018additive,
author = {Tofail, Syed A M and Koumoulos, Elias P and Bandyopadhyay, Amit and Bose, Susmita and O'Donoghue, Lisa and Charitidis, Costas},
journal = {Materials today},
number = {1},
pages = {22--37},
publisher = {Elsevier},
title = {{Additive manufacturing: scientific and technological challenges, market uptake and opportunities}},
volume = {21},
year = {2018}
}

@article{kurfess2014rethinking,
author = {Kurfess, Thomas and Cass, William J},
journal = {Research-Technology Management},
number = {5},
pages = {35--42},
publisher = {Taylor \& Francis},
title = {{Rethinking additive manufacturing and intellectual property protection}},
volume = {57},
year = {2014}
}

@article{warren2015modern,
author = {Warren, Mark},
journal = {Computer Fraud \& Security},
number = {6},
pages = {5--10},
publisher = {Elsevier},
title = {{Modern IP theft and the insider threat}},
volume = {2015},
year = {2015}
}

@book{gibson2021additive,
author = {Gibson, Ian and Rosen, David W and Stucker, Brent and Khorasani, Mahyar and Rosen, David and Stucker, Brent and Khorasani, Mahyar},
publisher = {Springer},
title = {{Additive manufacturing technologies}},
volume = {17},
year = {2021}
}

@article{chattopadhyay2025oneoptical,
  title={One Video to Steal Them All: 3D-Printing IP Theft through Optical Side-Channels},
  author={Chattopadhyay, Twisha and Ceschin, Fabricio and Garza, Marco E and Zyunkin, Dymytriy and Chhotaray, Animesh and Stebner, Aaron P and Zonouz, Saman and Beyah, Raheem},
  journal={arXiv preprint arXiv:2506.21897},
  year={2025}
}

@inproceedings{magneticjamarani2025practitioner,
  title={Practitioner Paper: Decoding Intellectual Property: Acoustic and Magnetic Side-Channel Attack on a 3D Printer},
  author={Jamarani, Amirhossein and Tu, Yazhou and Hei, Xiali},
  booktitle={International Conference on Security and Privacy in Cyber-Physical Systems and Smart Vehicles},
  pages={54--74},
  year={2025},
  organization={Springer}
}

@inproceedings{power_attack,
  title={Encryption is futile: Reconstructing 3d-printed models using the power side-channel},
  author={Gatlin, Jacob and Belikovetsky, Sofia and Elovici, Yuval and Skjellum, Anthony and Lubell, Joshua and Witherell, Paul and Yampolskiy, Mark},
  booktitle={Proceedings of the 24th International Symposium on Research in Attacks, Intrusions and Defenses},
  pages={135--147},
  year={2021}
}

@article{vibration,
  title={The possibility to recreate the shapes of objects on the basis of printer vibration in the additive printing process},
  author={Sta{\'n}czak, Andrzej and Kubiak, Ireneusz and Przybysz, Artur and Witenberg, Anna},
  journal={Applied Sciences},
  volume={11},
  number={11},
  pages={5305},
  year={2021},
  publisher={MDPI}
}

@inproceedings{magneticsong2016my,
  title={My smartphone knows what you print: Exploring smartphone-based side-channel attacks against 3d printers},
  author={Song, Chen and Lin, Feng and Ba, Zhongjie and Ren, Kui and Zhou, Chi and Xu, Wenyao},
  booktitle={Proceedings of the 2016 ACM SIGSAC Conference on Computer and Communications Security},
  pages={895--907},
  year={2016}
}

@article{acoustic-chhetri2017confidentiality,
  title={Confidentiality breach through acoustic side-channel in cyber-physical additive manufacturing systems},
  author={Chhetri, Sujit Rokka and Canedo, Arquimedes and Faruque, Mohammad Abdullah Al},
  journal={ACM Transactions on Cyber-Physical Systems},
  volume={2},
  number={1},
  pages={1--25},
  year={2017},
  publisher={ACM New York, NY, USA}
}

@inproceedings{acoustical2016acoustic,
  title={Acoustic side-channel attacks on additive manufacturing systems},
  author={Al Faruque, Mohammad Abdullah and Chhetri, Sujit Rokka and Canedo, Arquimedes and Wan, Jiang},
  booktitle={2016 ACM/IEEE 7th international conference on Cyber-Physical Systems (ICCPS)},
  pages={1--10},
  year={2016},
  organization={IEEE}
}

@article{acoustickubiak2020usefulness,
  title={Usefulness of acoustic sounds from 3D printers in an eavesdropping process and reconstruction of printed shapes},
  author={Kubiak, Ireneusz and Przybysz, Artur and Sta{\'n}czak, Andrzej},
  journal={Electronics},
  volume={9},
  number={2},
  pages={297},
  year={2020},
  publisher={MDPI}
}

@article{moneysonigara2025point,
  title={Point-of-use upcycling of 3D printing waste for developing 3D-printed Zn--I 2 batteries},
  author={Sonigara, Keval K and Vaghasiya, Jayraj V and Mayorga-Martinez, Carmen C and Pumera, Martin},
  journal={Journal of Materials Chemistry A},
  volume={13},
  number={16},
  pages={11804--11816},
  year={2025},
  publisher={Royal Society of Chemistry}
}

@misc{marketsandmarketsGlobalPrinting,
	author = {},
	title = {{G}lobal 3{D} {P}rinting {M}arket {S}ize, {S}hare, {L}atest {T}rends \& {G}rowth {A}nalysis, 2024-2029 --- marketsandmarkets.com},
	howpublished = {\url{https://www.marketsandmarkets.com/Market-Reports/3d-printing-market-1276.html}},
	year = {},
	note = {[Accessed 14-07-2025]},
}

@article{asgar2025never,
  title={Never Trust the Manufacturer, Never Trust the Client: A Novel Method for Streaming STL Files for Secure Additive manufacturing},
  author={Asgar, Seyed Ali Ghazi and Reddy, Narasimha and Bukkapatnam, Satish TS},
  journal={arXiv preprint arXiv:2507.06421},
  year={2025}
}

@inproceedings{rossel2025security,
  title={Security Implications of Malicious $\{$G-Codes$\}$ in 3D Printing},
  author={Rossel, Jost and Mladenov, Vladislav and W{\"o}rdenweber, Nico and Somorovsky, Juraj},
  booktitle={34th USENIX Security Symposium (USENIX Security 25)},
  pages={1867--1885},
  year={2025}
}

@inproceedings{moore2016vulnerability,
  title={Vulnerability analysis of desktop 3D printer software},
  author={Moore, Samuel and Armstrong, Phillip and McDonald, Todd and Yampolskiy, Mark},
  booktitle={2016 Resilience Week (RWS)},
  pages={46--51},
  year={2016},
  organization={IEEE}
}

@INPROCEEDINGS{bioprint,
  author={Ahsan, Muhammad and Najarro-Blancas, Barry and Ebode, Johanna Tsala and Lewinski, Nastassja and Ahmed, Irfan},
  booktitle={2025 IEEE International Symposium on Hardware Oriented Security and Trust (HOST)}, 
  title={3D Bioprinter Firmware Attacks: Categorization, Implementation, and Impacts}, 
  year={2025},
  volume={},
  number={},
  pages={99-110},
  doi={10.1109/HOST64725.2025.11050047}}

@article{moore2017implications,
  title={Implications of malicious 3D printer firmware},
  author={Moore, Samuel Bennett and Glisson, William Bradley and Yampolskiy, Mark},
  year={2017}
}

@ARTICLE{flaw3d,
  author={Pearce, Hammond and Yanamandra, Kaushik and Gupta, Nikhil and Karri, Ramesh},
  journal={IEEE/ASME Transactions on Mechatronics}, 
  title={FLAW3D: A Trojan-Based Cyber Attack on the Physical Outcomes of Additive Manufacturing}, 
  year={2022},
  volume={27},
  number={6},
  pages={5361-5370},
  doi={10.1109/TMECH.2022.3179713}}

@inproceedings{asgar2026quietprint,
author = {Ghazi Asgar, Seyed Ali and Reddy, Narasimha},
title = {QuietPrint: Protecting 3D Printers Against Acoustic Side-Channel Attacks},
year = {2026},
isbn = {9798400723131},
publisher = {Association for Computing Machinery},
address = {New York, NY, USA},
url = {https://doi.org/10.1145/3775042.3807880},
doi = {10.1145/3775042.3807880},
booktitle = {Proceedings of the 12th ACM Cyber-Physical System Security Workshop},
pages = {25–34},
numpages = {10},
location = {Bangalore, India},
series = {CPSS '26}
}

@article{chhetri2019tool,
  title={Tool of spies: Leaking your ip by altering the 3d printer compiler},
  author={Chhetri, Sujit Rokka and Barua, Anomadarshi and Faezi, Sina and Regazzoni, Francesco and Canedo, Arquimedes and Al Faruque, Mohammad Abdullah},
  journal={IEEE Transactions on Dependable and Secure Computing},
  volume={18},
  number={2},
  pages={667--678},
  year={2019},
  publisher={IEEE}
}

@inproceedings{liang2022hiding,
  title={Hiding My Real Self! Protecting Intellectual Property in Additive Manufacturing Systems Against Optical Side-Channel Attacks.},
  author={Liang, Sizhuang and Beyah, Raheem}
}

@INPROCEEDINGS{qfactorSNR,
  author={Freude, Wolfgang and Schmogrow, René and Nebendahl, Bernd and Winter, Marcus and Josten, Arne and Hillerkuss, David and Koenig, Swen and Meyer, Joachim and Dreschmann, Michael and Huebner, Michael and Koos, Christian and Becker, Juergen and Leuthold, Juerg},
  booktitle={2012 14th International Conference on Transparent Optical Networks (ICTON)}, 
  title={Quality metrics for optical signals: Eye diagram, Q-factor, OSNR, EVM and BER}, 
  year={2012},
  volume={},
  number={},
  pages={1-4},
  doi={10.1109/ICTON.2012.6254380}}

@book{edwards2016foundations,
  title={Foundations for microstrip circuit design},
  author={Edwards, Terry C and Steer, Michael B},
  year={2016},
  publisher={John Wiley \& Sons}
}

@INPROCEEDINGS{crc,
  author={Koopman, P. and Chakravarty, T.},
  booktitle={International Conference on Dependable Systems and Networks, 2004}, 
  title={Cyclic redundancy code (CRC) polynomial selection for embedded networks}, 
  year={2004},
  volume={},
  number={},
  pages={145-154},
  doi={10.1109/DSN.2004.1311885}}

@article{asgar2026firewall3d,
  title={Firewall3D: A Hardware Firewall for Defending 3D Printers Against Firmware Attacks},
  author={Asgar, Seyed Ali Ghazi and Reddy, Narasimha},
  journal={arXiv preprint arXiv:2607.10484},
  year={2026}
}

@inproceedings{basu2026scream,
  title={Scream: Secure channels for real-time evaluation of additive manufacturing},
  author={Basu Roy, Prithwish and Blocklove, Jason and Bhargava, Mudit and Pearce, Hammond and Krishnamurthy, Prashanth and Sinanoglu, Ozgur and Gupta, Nikhil and Khorrami, Farshad and Karri, Ramesh},
  booktitle={Proceedings of the ACM Asia Conference on Computer and Communications Security},
  pages={234--249},
  year={2026}
}

@article{jamarani2026non,
  title={A Non-Line-of-Sight, Multi-Modality-based Side-Channel IP Theft Attack on Additive Manufacturing Using Dual Smartphones},
  author={Jamarani, Amirhossein and Afroze, Diba and Tu, Yazhou and Yampolskiy, Mark and Hei, Xiali},
  journal={arXiv preprint arXiv:2607.00186},
  year={2026}
}

\clearpage

\appendix

\begin{flushleft}
    {\Large\bfseries Appendix}\\[5pt]
\end{flushleft}

\section{Firmware for Magnetic Data Transmission}
\label{app:firmware}
Algorithm~\ref{alg:firmware} presents the firmware-level
implementation of the proposed magnetic covert channel.
The algorithm summarizes the G-code processing, data
encoding, frame construction, and magnetic transmission
procedures described in Section~\ref{sec:attackMethod}.
\begin{algorithm}[H]
\caption{Firmware for Magnetic Data Transmission}\label{alg:firmware}
\footnotesize
\begin{algorithmic}
\STATE Read $\mathbf{G\text{-}code}$ file from SD card
\FOR{each line in $\mathbf{G\text{-}code}$}
    \IF{line contains a motion command (\texttt{G0}, \texttt{G1})}
        \STATE Extract $X, Y, Z, E$ values from line
        \STATE Scale $X, Y$ (and $Z$, if present) and convert to 12-bit  integers
        \STATE Set $Z$-flag bit: $1$ if line specifies a $Z$ value, else $0$
        \STATE Set $E$-flag bit: $1$ if line specifies extrusion, else $0$
        \IF{$Z$-flag $= 1$}
            \STATE Store $Z$ value in the 12-bit \texttt{X/Z} field
        \ELSE
            \STATE Store $X$ value in the 12-bit \texttt{X/Z} field
        \ENDIF
        \STATE $\mathbf{data} = [\texttt{X/Z}, Y, Z\text{-flag}, E\text{-flag}]$ \COMMENT{26-bit data field}
        \STATE Compute CRC-8 checksum over $\mathbf{data}$
        \STATE Assemble packet: $[\text{Start bit}, \mathbf{data}, \text{CRC-8}, \text{Stop bit}]$
        \FOR{each bit in packet}
            \IF{bit $= 1$}
                \STATE Set OutputPin to 1
            \ELSE
                \STATE Set OutputPin to 0
            \ENDIF
            \STATE Wait for $\Delta t = 1/\text{baud\_rate}$
        \ENDFOR
    \ENDIF
\ENDFOR
\end{algorithmic}
\end{algorithm}

\end{document}